\documentclass[12pt,oneside,letterpaper]{article}
\usepackage{titlesec}
\titleformat*{\section}{\large\bfseries}
\titleformat*{\subsection}{\normalsize\bfseries}
\usepackage{amssymb}
\usepackage{amsmath}
\usepackage[dvips]{graphicx}
\usepackage{setspace}
\usepackage{stackrel}
\usepackage{amsfonts}
\usepackage{fancyhdr}
\usepackage[dvipsnames]{xcolor}
\usepackage{caption}
\usepackage{graphicx}
\usepackage{rotating}
\usepackage{comment}
\usepackage{color}
\usepackage{cite}
\usepackage{braket}
\usepackage{pst-node} 

\usepackage{subfig}

\numberwithin{equation}{section}

\definecolor{darkgreen}{rgb}{0,0.5,0}
\definecolor{darkblue}{rgb}{0,0,0.6}
\definecolor{purple}{rgb}{0.4,.2,0.7}

\newcommand{\f}{\frac}

\newcommand{\be}{\begin{equation}}
\newcommand{\ee}{\end{equation}}

\usepackage{tikz}
\usetikzlibrary{matrix}
\usetikzlibrary{decorations.markings,calc,shapes,decorations.pathmorphing,patterns,decorations.pathreplacing}
\usetikzlibrary{positioning}

\definecolor{penroseblue}{RGB}{94,153,220}
\definecolor{penrosered}{RGB}{158,28,74}

\usepackage[colorlinks=true,citecolor=darkgreen,linkcolor=black,urlcolor=purple]{hyperref}

\usepackage{pdfsync}

\makeatletter
\newcommand*{\defeq}{\mathrel{\rlap{%
                     \raisebox{0.3ex}{$\m@th\cdot$}}%
                     \raisebox{-0.3ex}{$\m@th\cdot$}}%
                     =} 
\makeatother

\def\be{\begin{eqnarray}}
\def\ee{\end{eqnarray}}

\newcommand{\bea}{\begin{eqnarray}}
\newcommand{\eea}{\end{eqnarray}}

\def\ben{\begin{equation}}
\def\een{\end{equation}}

\let\a=\alpha \let\b=\beta  \let\d=\delta 
   
\let\l=\lambda \let\m=\mu \let\n=\nu  \let\r=v
  \def\ben{\begin{equation}}
\def\een{\end{equation}}

\let\a=\alpha \let\b=\beta  \let\d=\delta 
   
\let\l=\lambda \let\m=\mu \let\n=\nu  \let\r=v

\let\f=\frac

\def\be{\begin{equation}}
\def\ee{\end{equation}}
\def\ba{\begin{array}}
\def\ea{\end{array}}
\def\del{\partial}

\def\vol{{\rm Vol}}

\let\f=\frac

\def\be{\begin{equation}}
\def\ee{\end{equation}}
\def\ba{\begin{array}}
\def\ea{\end{array}}
\def\del{\partial}

\def\vol{{\rm Vol}}

\usepackage{physics}

\def\ba#1\ea{\begin{align}#1\end{align}}
\def\bs#1\es{\begin{split}#1\end{split}}

\usepackage{amsmath}

\usepackage[top=1in, bottom = 1in, left = 1in, right = 1in]{geometry}

\allowdisplaybreaks  

\begin{document}
\onehalfspacing

\begin{center}

~
\vskip5mm

{\LARGE  {
Holography for AdS gravity with \\
conformal boundary conditions
}}

\vskip8mm

Kuroush Allameh, Sunil Kumar Sake, and Edgar Shaghoulian

\vskip8mm
{ \it UC Santa Cruz\\
Physics Department\\
1156 High Street\\
Santa Cruz, CA 95064}


\end{center}

\vspace{4mm}

\begin{abstract}
\noindent We propose a holographic dual to AdS gravity with conformal boundary conditions, where one fixes the conformal class of metric and trace of the extrinsic curvature $K$. The dual theory couples the holographic CFT to a dynamical sector for the Weyl mode. In even boundary dimensions, this dynamical sector includes the higher-dimensional Liouville theory introduced by Levy and Oz. The coupled sectors are deformed by a marginal operator given by the gravitationally dressed, higher-dimensional $T\bar{T}$ operator. The strength of the coupling corresponds to the trace of the extrinsic curvature $K$. As checks on the duality, we match partition functions and show how the bulk radial Hamiltonian constraint  is recovered through the Weyl mode's equation of motion. 

\end{abstract}



\thispagestyle{empty}
\pagebreak
\pagestyle{plain}

\setcounter{tocdepth}{3}
{}
\vfill
\clearpage
\setcounter{page}{1}

\tableofcontents
\newpage
\section{Introduction}
Understanding holography in spacetimes that do not come naturally equipped with a timelike or null boundary has been a thorny puzzle since the advent of holography itself. Perhaps the holographic principle is vacuous, since it explicitly references such a boundary. Recently, many authors have explored the inclusion of an observer or timelike boundary into an otherwise observerless, boundaryless system to aid in a holographic description. A prime example is an observer in de Sitter space \cite{Anninos:2011af, Chandrasekaran:2022cip}. We will focus on the introduction of a boundary, on which we will place conformal boundary conditions for the gravitational sector. These boundary conditions fix the conformal class of the metric and the trace of the extrinsic curvature $K$. We will work in Euclidean signature, and we will work in AdS spacetimes, where there is a natural asymptotic boundary, although the boundary we will consider can live anywhere in the bulk. 

One of the original motivations for these boundary conditions in Euclidean signature is their elliptic nature \cite{Anderson:2006lqb,Witten:2018lgb}, which contrasts the non-elliptic nature of more standard, Dirichlet boundary conditions \cite{Avramidi:1997sh}. Beginning with \cite{Anninos:2023epi}, calculations on the thermodynamics of horizons using conformal boundary conditions have  revealed extensive scaling of the entropy at high temperature \cite{Anninos:2024wpy, Banihashemi:2024yye, Anninos:2024xhc,Galante:2025emz}. Moreover, in a perturbative expansion around high temperature, the thermodynamics satisfies the predictions of the thermal effective action in a putative boundary dual \cite{Banihashemi:2025qqi}. Motivated by this evidence, a holographic dual to AdS$_3$ gravity with conformal boundary conditions was proposed \cite{Allameh:2025gsa}. The boundary dual of \cite{Allameh:2025gsa} took the holographic CFT$_2$ dual to AdS$_3$ gravity with asymptotic boundary, coupled it to timelike Liouville theory, and deformed by an exactly marginal operator. This exactly marginal operator corresponds to the $T\bar{T}$ operator dressed by the Liouville field. The strength of the deformation maps to $K$ in the bulk. The central charge of the matter sector is balanced by the central charge of the Liouville sector, giving a net vanishing conformal anomaly. 

Our goal in this paper is to generalize this duality to $d > 2$, and study AdS$_{d+1}$ holography with conformal boundary conditions. Using ideas similar to \cite{Allameh:2025gsa}, we will propose a boundary dual for this system. While we no longer have the crutch of Liouville theory, we will discover a   theory governing the dynamics of the Weyl mode, which will then be coupled to the holographic CFT$_d$ dual to AdS$_{d+1}$ gravity, and we will deform by the higher-dimensional $T^2$ operator of \cite{Taylor:2018xcy, Hartman:2018tkw}, gravitationally dressed by the Weyl mode to become exactly marginal at large $N$. The theory governing the Weyl mode has appeared in the past. Antoniadis and Mottola encountered it when studying the conformal mode sector of Einstein gravity \cite{Antoniadis:1991fa}. We will see the same theory appear because our boundary theory will have a sector governed by the Einstein-Hilbert action. In even boundary dimensions there is additional dynamics implied by the conformal anomaly. This theory was proposed by Levy and Oz to be a higher-dimensional generalization of Liouville theory \cite{Levy:2018bdc}. It is nice to resurrect things from the past. Just as in 2d, this theory will balance the conformal anomalies of the matter theory, ensuring vanishing net conformal anomalies. We will use the full boundary theory to compute various partition functions and match with the bulk, in addition to matching the Weyl mode's equation of motion with the bulk radial Hamiltonian constraint. 

By now, many interesting papers have appeared studying these boundary conditions from various perspectives. In Lorentzian signature, linearized gravity with conformal boundary conditions has been studied in flat, dS and AdS cases \cite{Anninos:2023epi, Anninos:2024wpy, Anninos:2024xhc, Galante:2025emz, Anninos:2025zgr, Arias:2026csl}, and the problem of the well-posedness of the corresponding initial boundary value problem is also discussed in this context \cite{An:2021fcq, Liu:2025xij}. Conformal boundary conditions with boundaries at non-constant cutoff were studied in \cite{Hamdan:2026olq}, showing that wiggly cutoffs sometimes dominate over non-wiggly cutoffs. A prescient early work studied conformal boundary conditions in AdS$_3$ and connected them to constant-mean-curvature flow in the bulk \cite{Coleman:2020jte}. Various other aspects of these boundary conditions are studied in \cite{Caceres:2026yvs, Krishna:2026eoq,Anninos:2026bmd,Galante:2025tnt,Callebaut:2026hso,Parvizi:2025shq,Parvizi:2025wsg,Sheikh-Jabbari:2025kjd,Galante:2026utq}.

We will begin by analyzing the bulk theory and calculating various partition functions in Section \ref{blkthry}. The bulk of the paper will then be devoted to writing down the proposed boundary theory in Section \ref{bdrythry} and reproducing {the bulk results from the proposed boundary theory} in Sections \ref{hottorusZ}-\ref{sphereZ}.

\section{Bulk theory}\label{blkthry}
In this section we will write down our bulk theory and compute some of its semiclassical saddles. Setting the AdS scale $\ell=1$, the action is \cite{York:1972sj,York:1986lje,Odak:2021axr}
\be\label{cbcact}
I_{CBC} = - \f{1}{16\pi G} \int d^{d+1} x \sqrt{\mathcal{G}} (\mathcal{R}+d(d-1)) - \f{1}{8\pi G d} \int d^d x \sqrt{g}K\,.
\ee
This action is consistent with conformal boundary conditions, where we fix the conformal class of boundary metric and trace of extrinsic curvature $K$. Choosing $K > d$ generically leads to the boundary living at some finite location in the AdS spacetime. 

Another way to write the action is as follows:
\begin{align}
I'_{CBC} &=  -\f{1}{16\pi G} \int d^{d+1} x \sqrt{\mathcal{G}} (\mathcal{R} +d(d-1))-\f{1}{8\pi G} \int d^d x \sqrt{g} \left(K - \f{d-1}{d}\,K_0\right).
\end{align}
Here we have the usual Gibbons-Hawking-York term, but we add a cosmological constant term. This action accommodates conformal boundary conditions with $K = K_0$. To  see this, vary the full action and impose the bulk equations of motion to get 
\begin{align}
    \d I'_{CBC}  =- \f{1}{16 \pi G} \int d^d x\sqrt{g}\left(K_{\m\n} -  K g_{\m\n}+\frac{d-1}{d} K_0 g_{\m\n}\right) \d g^{\m\n}\,.
\end{align}
We  define the conformal metric $\bar{g}^{\m\n}=g^{1/d}g^{\m\n}$, which is unique in a conformal class -- note that $\bar{g}=1$ and does not rescale with a change of coordinates, so $\bar{g}_{\mu\nu}$ is a tensor density rather than a tensor. We decompose the variation $\d g^{\m\n}$ into an overall size or Weyl mode variation $\d g$, and a conformal class variation $\d \bar{g}^{\m\n}$:
\be\label{vardecomp}
\d g^{\m\n}= -\f 1 d g^{-1/d - 1} \bar{g}^{\m\n} \d g + g^{-1/d} \d \bar{g}^{\m\n} = \f 1 d g^{\m\n} g_{\a\b} \d g^{\a\b} + g^{-1/d} \d \bar{g}^{\m\n}
\ee
Our action variation therefore becomes
\begin{align}
\d I'_{CBC} = &- \f{1}{16 \pi G} \int d^d x \sqrt{g}\,g^{-1/d}\left(K_{\m\n} - K g_{\m\n}+\f{d-1}{d}K_0 g_{\m\n}\right) \d \bar{g}^{\m\n} \\
&+ \f{d-1}{16 \pi Gd} \int d^d x\sqrt{g}\,(K-K_0) g_{\m\n}\d g^{\m\n} 
\end{align}
Interestingly, we can see that this form of action accommodates many sorts of boundary conditions:
\begin{align}
    \text{Neumann/Umbilic:}&\qquad K_{\m\n} - K g_{\m\n} + \f{d-1}{d} g_{\m\n}K_0 = 0 \implies K = K_0\\
    \text{Conformal:}&\qquad \delta \bar{g}^{\m\n} = 0\,,\qquad K = K_0\\
    \text{Dirichlet:}&\qquad \delta g^{\m\n} = 0
\end{align}
The first boundary condition is often found in the context of tensionful end-of-the-world branes, where the $K_0$ term is the tension of the brane. It is also an appropriate boundary term for umbilic boundary conditions, $K_{\m\n} = \omega  g_{\m\n}$, for some chosen constant $\omega$, which in this case means $\omega = K_0/d$.  This boundary condition has a remarkable, nonlinear well-posedness property in Lorentzian signature \cite{Fournodavlos:2021eye}. 

In the asymptotic AdS limit $K \rightarrow d$ the lack of curvature counterterms in the boundary action means we will generically have divergences. We cannot add such curvature counterterms since they are inconsistent with the variational principle. The modified boundary term for conformal boundary conditions, however, will cure the leading divergence that is usually cured by the cosmological constant counterterm in AdS. This is most easily seen in the second form of the action, where setting $K_0 = d$ makes the cosmological constant term exactly equal to the value needed for the holographic cosmological constant counterterm.

The action we will take for Dirichlet boundary conditions at any cutoff is 
\be\label{dbcact}
I_{DBC} = -\f{1}{16\pi G} \int d^{d+1} x \sqrt{\mathcal{G}} (\mathcal{R} +d(d-1))-\f{1}{8\pi G} \int d^d x \sqrt{g} \left(K -(d-1)\right)+\sum_{n=1,n\neq \frac{d}{2}}^{\infty}I_{ct}^{(n)}\,.
\ee
The notation $I_{ct}^{(n)}$ refers to the holographic counterterm at $n^{th}$ order in curvature, e.g. $I_{ct}^{(1)}$ is the Ricci scalar counterterm which appears for $d \geq 3$. The constraint $n \neq d/2$ on the sum is there to indicate that for $d = 2n$, the counterterm $I_{ct}^{(d/2)}$ does not enter. Note that there is an anomaly that is closely related to this counterterm (i.e. it is the finite piece of the counterterm obtained by dimensional regularization). Whether we use $I_{CBC}$ or $I'_{CBC}$ will not make a difference, but for notational ease we will henceforth use $I_{CBC}$. 

Let us now briefly discuss the stress tensor for conformal boundary conditions. The on-shell variation of the action \eqref{cbcact} gives 
\begin{equation}\label{Icbcon-shellvariation}
    \delta I_{CBC}=-\frac{1}{16\pi G}\int d^d x\sqrt{g}\left(K_{\mu\nu}-\f{K}{d}g_{\mu\nu}\right)\delta g^{\mu\nu}+\f{d-1}{8\pi Gd}\int d^dx \sqrt{g}\, \delta K.
\end{equation}
Using \eqref{vardecomp} we can calculate a conformal Brown-York stress tensor \cite{Odak:2021axr, Banihashemi:2024yye}
\begin{equation}
    T_{\m\n}^{CBC}=-\frac{2}{\sqrt{\bar{g}}}\frac{\delta I_{CBC}}{\delta \bar{g}^{\m\n}}=\f{g^{1/2-1/d}}{8\pi G}\left(K_{\m\n}-\frac{K}{d} g_{\m\n}\right).
\end{equation}
It follows that the above quantity is also a tensor density similar to $\bar{g}_{\mu\nu}$, since it carries a power of the determinant $g$, and $g$ scales by the Jacobian squared under a change of coordinates. Also,  $\sqrt{\bar{g}}=1$ but we wrote it explicitly nonetheless for uniformity of notation. It is worth noting that this object is manifestly traceless, hinting at the conformal nature of the theory. 

We can also consider another decomposition of the boundary metric given by $g_{\mu\nu}=e^{2\Phi}\tilde{g}_{\mu\nu}$ where we separated an arbitrary Weyl mode $\Phi$, and a ``fiducial" metric $\tilde{g}_{\mu\nu}$ which is a representative of the conformal class of the boundary metric. For this decomposition we can write 
\begin{equation}
    \delta g^{\mu\nu}=e^{-2\Phi}\delta \tilde{g}^{\mu\nu}-2\tilde{g}^{\mu\nu}e^{-2\Phi}\delta\Phi.
\end{equation}
Using this we find 
\begin{equation}\label{tcbcphi}
    \tilde{T}_{\mu\nu}^{CBC}=-\frac{2}{\sqrt{\tilde{g}}}\frac{\delta I_{CBC}}{\delta \tilde{g}^{\mu\nu}}=\frac{e^{(d-2)\Phi}}{8\pi G}\left(K_{\mu\nu}-\frac{K}{d}g_{\m\n}\right).
\end{equation}
This object is also traceless and is well defined. For $\tilde{g}_{\mu\nu}$ a genuine tensor rather than a tensor density, the corresponding stress tensor defined above in \eqref{tcbcphi} is also a genuine tensor.
The metric $\tilde{g}_{\m\n}$ is not uniquely specified in each conformal class, however, it will be convenient for us to consider representatives of conformal class with non-unit determinant later on (see the sphere partition function calculation in this section and in section \ref{sphereZ}), so we will take \eqref{tcbcphi} as the definition of the conformal stress tensor in the rest of the paper. {Let us also mention that, in the rest of the paper, quantities with and without tildes are defined with respect to $\tilde{g}_{\m\n}$ and ${g}_{\m\n}$, respectively.}

We now proceed to do some calculations with the bulk theory we introduced above.

\subsection{$\log Z[S^d]$}
We first compute the on-shell action when our boundary conformal class of metric includes $S^d$ as a representative. We assume the dominant bulk solution is given by
\be
ds^2 = \f{dr^2}{1+r^2} + r^2 d\Omega_d^2\,.
\ee
At constant $r_c$ we have
\be\label{krcsphere}
K = d \sqrt{1+ r_c^{-2}}\implies r_c = \f{d}{\sqrt{K^2-d^2}}\,.
\ee
Using the Ricci scalar $\mathcal{R} = -d(d+1)$, we find 
\begin{align}
\log Z[S^d] &= -\f{d}{8\pi G} \int d^{d+1} x \sqrt{\mathcal{G}} + \f{K}{8\pi G d} \int d^d x \sqrt{g} \\
&= \f{2\pi^{\f{d+1}{2}}}{8\pi G\Gamma[\f{d+1}{2}]}\left(-d \int_0^{r_c} dr \f{r^d}{\sqrt{1+r^2}}+ K \f{r_c^d}{d}\right)\\
&= \f{2\pi^{\f{d+1}{2}}}{8\pi G\Gamma[\f{d+1}{2}]}\left(\f{d}{\sqrt{K^2-d^2}}\right)^d \left(\f K d - \f{d^3 \,{}_2 F_1\left(\f 1 2, \f{d+1}{2}; \f{d+3}{2}; \f{d^2}{d^2-K^2}\right)}{d(d+1) \sqrt{K^2-d^2}}\right)\,.\label{logZgen}
\end{align}
Some explicit expressions for low dimensions are given by
\begin{align}\label{logZs}
\log Z[S^2] &= \f{1}{4G} \log \f{K+2}{K-2} \,,\\
\log Z[S^3] &=\f{\pi}{2G}\left(\f{K}{\sqrt{K^2-9}}-1\right)\,,\\
\log Z[S^4] &= \f{\pi}{4G} \log \f{K-4}{K+4} + \f{2\pi K}{G(K^2-16)}  \,,\\
\log Z[S^5] &= \frac{\pi^{2}}{6G} \left[\frac{K^{3}}{(K^{2}-25)^{3/2}}-\frac{3K}{\sqrt{K^{2}-25}}+2\right].
\end{align}
We see that the log terms only appear in even dimensions and diverge as $K \rightarrow d$, reflecting the conformal anomaly of the ordinary AdS/CFT problem. We also see power-law divergences as $K \rightarrow d$ for $d > 2$;  this is due to the lack of curvature counterterms in our boundary action.

\subsection{Finite-temperature torus and sphere partition functions}
In this subsection we will consider the finite-temperature partition functions on a spatial torus ${\mathbb{T}}^{d-1}$ and a spatial sphere $S^{d-1}$. These have been computed in \cite{Banihashemi:2025qqi}, so we will simply quote the results and make some remarks. 

For the torus partition function, we consider a general torus with arbitrary twists  as a representative of the conformal class of the boundary metric. At high temperature we assume the dominant bulk geometry is given by the boosted, toroidally compactified AdS-Schwarzschild black brane with inverse temperature $\beta$ and angular potentials $\Omega_i$. Its partition function is given by 
\be
\log Z[S^1_{\tilde\beta}\times{\mathbb{\tilde T}}^{d-1}] = \f{1}{4dG} \left[\f{4\pi}{d^2}\left(K - \sqrt{K^2 - d^2}\right)\right]^{d-1} \f{\text{Vol}[\tilde{{\mathbb{T}}}^{d-1}]}{\tilde{\b}^{d-1}\left(1-\sum_i \tilde\Omega_i^2\right)^{d/2}}\,.\label{toruspf}
\ee
The tildes on the potentials $\tilde{\b}$, $\tilde\Omega_i$ are there to remind us that these are defined in a scale-invariant way and are dimensionless, e.g. the conformal inverse temperature $\tilde{\b}$ is defined as the proper size of the thermal circle divided by the overall scale of the torus, whereas the conformal angular velocity $\tilde{\Omega}_i$ is defined as the usual angular velocity times the scale of the torus (see \cite{Banihashemi:2025qqi} or \cite{Allameh:2025gsa} for more detail about $\tilde{\Omega}_i$). 
These are the well-defined quantities when we only fix the conformal class of metrics. 

This extensive scaling for the free energy is the leading piece of a full series in $\tilde\b$ that appears when we consider $\log Z[S_{\tilde \b}^1 \times S^{d-1}]$ at high temperature. We assume the dominant  bulk geometry in that case is the spherical AdS-Schwarzschild black hole. The subextensive corrections appear in powers of $\tilde\b^2$ as predicted by the thermal effective action \cite{Jensen:2012jh,Banerjee:2012iz}, e.g. the first subextensive correction scales as $1/\tilde{\b}^{d-3}$. While it is not possible to write a closed-form expression for the free energy, in \cite{Banihashemi:2025qqi} it was shown that the free energy can be written in the form of a thermal effective action
\be\label{s1sd1bulk}
-\log Z(\tilde\b) = \int d^{d-1} x \sqrt{\tilde g}\left(-\f{c_0}{\tilde\b^{d-1}} + \f{c_1}{\tilde\b^{d-3}} \tilde{R}+\cdots\right).
\ee
The Wilson coefficients are given by
\begin{align}
c_0 &=\f{1}{4dG} \left[\f{4\pi}{d^2}\left(K - \sqrt{K^2 - d^2}\right)\right]^{d-1},\label{wilsonc0} \\
c_1 &=\f{1}{4d(d-2)G} \left[\f{4\pi}{d^2}\left(K - \sqrt{K^2 - d^2}\right)\right]^{d-3} \left[1-\left(\f{K + \sqrt{K^2-d^2}}{2\sqrt{K^2-d^2}}\right)^{\f{d-2}{d}}\right].\label{wilsonc1}
\end{align}
The leading coefficient $c_0$ is the same coefficient that appears in $\log Z[S^1_{\tilde\beta}\times{\mathbb{\tilde T}}^{d-1}]$, as dictated by extensivity. 

\subsection{Hamiltonian constraint in the bulk}
The $d$-dimensional (radial) Hamiltonian constraint, without any bulk matter, is given by 
\be\label{Hconstraint0}
K^2 - K_{\m\n}K^{\m\n} - d(d-1) - R = 0\,.
\ee
Our conformal Brown-York stress tensor is given in  \eqref{tcbcphi} and repeated here
\be
\tilde{T}_{\m\n}^{CBC}  =  \f{e^{(d-2)\Phi}}{8\pi G} \left(K_{\m\n} - \f K d g_{\m\n}\right).
\ee
We write the tensor with upper indices as
\be
\tilde{T}^{\m\n}_{CBC} =\tilde{g}^{\rho\mu}\tilde{g}^{\sigma\nu}\tilde{T}_{\rho\sigma}^{CBC}=e^{4\Phi}g^{\rho\mu}g^{\sigma\nu}\f{e^{(d-2)\Phi}}{8\pi G} \left(K_{\rho\sigma} - \f K d g_{\rho\sigma}\right)=\f{e^{(d+2)\Phi}}{8\pi G} \left(K^{\m\n} - \f K d g^{\m\n}\right).
\ee
Rewriting these as 
\be\label{KintermsofT}
K_{\m\n} = 8 \pi G \tilde{T}_{\m\n}^{CBC} e^{(2-d)\Phi} + \f K d g_{\m\n}\,,\qquad K^{\m\n} = 8 \pi G \tilde{T}^{\m\n}_{CBC} e^{(-2-d)\Phi} + \f K d g^{\m\n}\,,
\ee
using
\be
R = e^{-2\Phi}[\tilde R - 2 (d-1) \tilde\Box \Phi - (d-2)(d-1) (\tilde \nabla \Phi)^2],
\ee
for a metric $g_{\m\n} = e^{2\Phi} \tilde{g}_{\m\n}$,  and plugging into the Hamiltonian constraint \eqref{Hconstraint0} gives
\be\label{Hconstraint1}
d e^{-2\Phi}\left(2\tilde{\Box} \Phi + (d-2) (\tilde\nabla \Phi)^2 - \f{\tilde{R}}{d-1}\right)-\f{64\pi^2 dG^2}{d-1} \tilde{T}^{\m\n}_{CBC}\tilde{T}_{\m\n}^{CBC} e^{-2d\Phi}+K^2 -d^2=0\,.
\ee
 Let's multiply this equation by $e^{d\Phi}/d$ to get
\be\label{Hconstraint2}
e^{(d-2)\Phi}\left(2\tilde\Box \Phi + (d-2) (\tilde\nabla \Phi)^2 - \f{\tilde R}{d-1}\right)-\f{64\pi^2 G^2}{d-1} \tilde{T}^{\m\n}_{CBC}\tilde{T}_{\m\n}^{CBC} e^{-d\Phi}+\left(K^2 -d^2\right)\f{e^{d\Phi}}{d}=0\,.
\ee
We could also write the Hamiltonian constraint in terms of the ordinary Brown-York stress tensor, i.e. the one obtained by using the action appropriate for Dirichlet boundary conditions:
\be
T_{\m\n}  = \f{1}{8\pi G}\left(K_{\m\n} - K g_{\m\n} +(d-1) g_{\m\n}\right) -\f{C_{\m\n}}{8\pi (d-2)G} \,,
\ee
where $C_{\m\n}$ comes from the curvature-dependent holographic counterterms, and will be defined more precisely in the next section.
For vanishing bulk matter the Hamiltonian constraint can be written in terms of this stress tensor as
\be
\begin{aligned}
    \label{traceflowbulk}
T^\m_\m &+\f{C^\m_\m }{8\pi (d-2)G} =\\ 
&-4\pi G\left(\left(T_{\m\n}+\f{C_{\m\n}}{8\pi (d-2)G}\right)^2-\f{1}{d-1}\left(T^\m_\m + \f{C^\m_\m}{8\pi (d-2)G} \right)^2\right)-\f{R}{16\pi G}\,.
\end{aligned}
\ee

\section{Boundary theory}\label{bdrythry}
Our boundary theory can be derived  by the procedure in \cite{Allameh:2025gsa}. If one begins with the holographic CFT dual to AdS$_{d+1}$ gravity with asymptotic boundary, then there are two key steps in this procedure. Roughly they correspond to (1) pushing the cutoff into the bulk and (2) changing the boundary conditions to conformal boundary conditions. Step (1) requires deforming by the $T^2$ operator, while step (2) requires subtracting off the holographic counterterms to turn $I_{DBC}$ in \eqref{dbcact} into $I_{CBC}$ in \eqref{cbcact}, and then integrating over the Weyl mode. This integration dresses all non-marginal operators to become marginal and provides a dynamical sector for the Weyl mode. 

For all $d>2$, momentarily ignoring the anomaly, the entire kinetics of the Weyl mode initially (i.e. at zero deformation) comes from the Ricci scalar counterterm, which gives a (wrong-sign) two-derivative term.  In even dimensions, this two-derivative action is supplemented by a higher-derivative action coming from the Wess-Zumino anomaly effective action, which completes into a higher-dimensional Liouville theory \cite{Levy:2018bdc}.

Our proposed boundary action is
\begin{align}
I &= I_m + (I_{CBC}-I_{DBC}) + \int d^d x \sqrt{g} \int_0^\lambda d \bar{\l} \, X(\bar{\lambda})\label{bdyactprop} \\
&=I_m -\sum_{n=1,n\neq \f{d}{2}}^{\infty}I_{ct}^{(n)} +\f{d-1}{8\pi G d} \int d^d x \sqrt{g}(K-d)  + \int d^d x \sqrt{g} \int_0^\l d \bar\l \, X(\bar{\lambda})\,,\label{bndryraw}
\end{align}
where $X$ is the higher-dimensional $T^2$ operator defined in \cite{Hartman:2018tkw}, and the action $I_m$ is that of the theory dual to AdS$_{d+1}$ gravity with asymptotic boundary. Once we make $X$ and $I_{ct}^{(n)}$ explicit and move everything to the fiducial metric, our Weyl mode will come to life.

Our deforming operator is given by 
\be\label{xoperator}
X(\lambda) = \left(T_{\m\n} + \f{\a_d}{\l^{\f{d-2}{d}}} C_{\m\n}\right)^2 - \f{1}{d-1} \left(T^\m_\m + \f{\a_d}{\l^{\f{d-2}{d}}}C^\m_\m\right)^2 + \f{1}{d\l}\f{\a_d}{\l^{\f{d-2}{d}}}\left(\f{d-2}{2}R+C^\m_\m\right),
\ee
where $T_{\m\n}$ is the stress tensor of $I_m+\int d^dx\sqrt{g}\int d\bar{\lambda}X$, i.e. the boundary counterpart of the Dirichlet Brown-York stress tensor. The tensor $C_{\m\n}$ is related to the stress tensor of the curvature counterterm action, $\sum^\infty_{n=1, n\neq d/2}I_{ct}^{(n)}$, through $T^{(ct)}_{\mu\nu}=-\alpha_d\lambda^{\frac{2-d}{d}}C_{\mu\nu}$. The parameters obey\footnote{ The definition of $\lambda$ above does not have the factor of $r_c^d$ found in \cite{Hartman:2018tkw} and much of the literature. This is because our deformation is for the boundary theory on the physical metric. From the bulk perspective, the physical metric is the induced metric on the boundary. In \cite{Hartman:2018tkw}, the deformation is defined on the ``fiducial" metric, defined from the bulk perspective as $ds^2_{fid} = r_c^{-2}ds^2_{phys}$. This means to get expressions on the physical metric, we can set $r_c = 1$ everywhere, including in the bulk expression for $\l$. Alternatively, we can repeat the derivation in \cite{Hartman:2018tkw}  for the deforming operator of the CFT on the physical metric, and we will find \eqref{xoperator}-\eqref{params}. Keep in mind that tildes in \cite{Hartman:2018tkw} refer to quantities defined on the physical metric, whereas in this paper they refer to quantities defined on the fiducial metric -- akh!}
\be\label{params}
\alpha_d = \f{1}{2^{\frac{d+4}{d}}d^{\frac{d-2}{d}}(d-2)(\pi G)^{2/d} }\,,\qquad \l = \f{4\pi G}{d }\,.
\ee

We can explicitly write $C_{\m\n}$ as
\be\begin{aligned}\label{cexp}
C_{\m\n} = G_{\m\n} &+ \f{2d \a_d \l^{2/d}}{d-4}\Bigg[2(R_{\m\rho\n\sigma} R^{\rho\sigma} - \f 1 4 g_{\m\n} R_{\rho\sigma}R^{\rho\sigma})-\f{d}{2(d-1)}\left(R R_{\m\n}-\f 1 4 g_{\m\n} R^2\right)\\
&-\f{1}{2(d-1)}\left(g_{\m\n}\square R+(d-2)\nabla_\m\nabla_\n R\right)+\square R_{\m\n}\Bigg]+\dots\, .
\end{aligned}
\ee
Because of the $\lambda^{2/d}$ factors hiding in $C_{\m\n}$, we will write this as 
\be\label{cij}
C_{\m\n} = \sum_{n=1,n\neq \f{d}{2}}^\infty C_{\m\n}^{(n)} = \sum_{n=1,n\neq \f{d}{2}}^\infty \lambda^{2(n-1)/d} x_{\m\n}^{(n)},
\ee
for $n$ denoting the power of curvatures, e.g. $C_{\m\n}^{(1)} = G_{\m\n}$. Now the $x_{\m\n}^{(n)}$ are independent of $\l$.
We define the stress tensor
\begin{equation}\label{smallt}
t_{\m\n}=T_{\m\n}+\f{\alpha_d}{\lambda^{\f{d-2}{d}}}C_{\m\n},
\end{equation}
which is $T_{\m\n}$ with the contributions of the curvature counterterms subtracted from it.
In this notation we can write the deforming operator \eqref{xoperator} as 
\be\label{xoperator2}
X = t_{\m\n}t^{\m\n} - \f{1}{d-1} \left(t^\m_\m\right)^2 + \f{1}{d\l}\f{\a_d}{\l^{\f{d-2}{d}}}\sum_{n=2,n\neq\frac{d}{2}}^{\infty} C_\m^{(n)\m}.
\ee
We can use the decomposition \eqref{cij} to perform the integral  of the last term in $X$ with respect to $\bar\l$:
\begin{equation}
\begin{aligned}\label{id1}
\f{\a_d}{d}\int _0^\l &\f{d\bar\l}{\bar\l^{\f{2d-2}{d}}} \sum_{n=2,n\neq\frac{d}{2}}^{\infty} C_\m^{(n)\m} \\&= \f{\a_d}{d}\int_0^\l d\bar\l \sum_{n=2,n\neq\frac{d}{2}}^{\infty}\bar\l^{\f{2n-2d}{d}} x_\m^{(n)\m} \sim \f{\a_d}{d} \sum_{n=2,n\neq\frac{d}{2}}^{\infty} \f{\l^{\f{2n-d}{d}}}{(2n-d)/d} \, x_\m^{(n)\m} \\
&= \f{\a_d}{d} \sum_{n=2,n\neq\frac{d}{2}}^{\infty} \f{\l^{(2-d)/d}}{(2n-d)/d} C_\m^{(n)\m} =-\sum_{n=2,n\neq\frac{d}{2}}^{\infty} \f{1}{2n-d}T_\m^{(n)\m} = \sum_{n=2,n\neq\frac{d}{2}}^{\infty} \mathcal{L}^{(n)}\,,
\end{aligned}
\end{equation}
where in the second-to-last expression we used  that the contribution to the stress tensor from the $n^{th}$ counterterm is given by $T_{\m\n}^{(n)}= -\a_d\l^{\f{2-d}{d}} C_{\m\n}^{(n)}$, and in the last expression we used $
(d-2n)\mathcal{L}^{(n)} = T_\m^{(n)\m}$, with $\mathcal{L}^{(n)}$ being the Lagrangian for the $n^{th}$ counterterm,
which is valid up to total derivatives. The squiggle $\sim$ is used above because there are some singular terms we have left out: for $d > 2n$ there are divergences from the evaluation of the integral at the lower limit $\l = 0$, but these cancel against identical divergences (with the opposite sign) from the lower limit of the rest of the $X$ integral. The squiggle is due to dropping these terms that cancel anyway in our full action. In even dimensions we will have a leftover piece from the lower limit of the $X$ integral, which will be related to the anomaly.\footnote{\label{footnotexfinite}Using \eqref{params}, the Hamiltonian constraint \eqref{traceflowbulk} is the trace flow equation
\begin{equation}
T^\m_\m=-d\lambda\,X\,,
\end{equation}
with $X$ as in \eqref{xoperator2}. As $\lambda\to0$,
$T_{\m\n}$ becomes the holographic CFT stress tensor, whose trace vanishes for odd $d$
and equals the anomaly $\mathcal{A}$ for even $d$. Hence
\begin{equation}
X=-\frac{\mathcal{A}}{d\lambda}+\ldots\,,
\end{equation}
where the dots are less singular than $1/\lambda$ as $\lambda\rightarrow0$. Equivalently, the pure curvature terms in \eqref{xoperator2}
with $n$ powers of curvature scale as $\lambda^{2(n-d)/d}$, both in
$t_{\m\n}t^{\m\n}-\frac{1}{d-1}(t^\m_\m)^2$ and in the $C^{(n)}$ sum. For $n<d/2$ they
cancel against each other, for $n=d/2$ they leave the $1/\lambda$ anomaly term, and for $n>d/2$ they are less singular than $1/\lambda$. The $\bar\lambda$
integral of $X$ therefore converges at its lower limit for odd $d$, and for even $d$
has only the logarithmic divergence $\frac{1}{d}\int d^dx\sqrt{g}\,\mathcal{A}\log\epsilon$
for a lower limit cutoff $\bar\lambda=\epsilon$. See section \ref{sphereZ} where we analyze this cancellation for the explicit example of the sphere.}

Altogether our boundary action becomes
\be
\begin{aligned}
    I=I_m &-\f{1}{16\pi G(d-2)}\int d^d x \sqrt{g} \,R  +\f{d-1}{8\pi G d} \int d^d x \sqrt{g}(K-d)   \\
    &+ \int d^d x \sqrt{g} \int^\l d \bar\l \, \left(t_{\m\n} t^{\m\n} - \f{1}{d-1}(t^\m_\m)^2\right).
\end{aligned}
\ee
Two things have happened here. First, as stated above, the lower limit of the integral is dropped due to it cancelling against the lower limit of the rest of the $X$ integral. Second, the sum of quadratic and higher curvature counterterms $\sum_{n= 2,n\neq d/2} I_{ct}^{(n)}$ cancelled against the quadratic and higher curvature counterterm contributions to $C_\m^\m$ in the deformation operator $X$. We are left with only the Ricci scalar counterterm $I_{ct}^{(1)}$, which we wrote out explicitly.

We now write the metric of our boundary theory $g_{\m\n}$ in terms of a fiducial metric as $g_{\m\n} = e^{2\Phi} \tilde{g}_{\m\n}$. Moving everything to the fiducial metric lets us write our boundary action as 
\begin{equation}
\label{actiond}
\boxed{
\begin{aligned}
I=I_m[\tilde{g}] &+ I_{WZ}[\Phi,\tilde{g}]
  - \f{1}{16\pi (d-2)G}\int d^d x \sqrt{\tilde g}
    \left(\tilde{R}+(d-1)(d-2)(\tilde\nabla \Phi)^2\right)e^{(d-2)\Phi} \\
&+ \int d^d x \sqrt{\tilde g}\,\m e^{d\Phi}
  + \int d^d x \sqrt{\tilde g} \int^\l d\bar\l\,
    \left(\tilde t_{\m\n} \tilde t^{\m\n}
    - \f{1}{d-1}(\tilde t^\m_\m)^2\right)e^{-d\Phi},
\end{aligned}
}
\end{equation}
where we used $R = e^{-2\Phi}(\tilde{R} -2(d-1)\tilde\Box \Phi - (d-1)(d-2)(\tilde\nabla\Phi)^2)$ and integrated the $\tilde\Box \Phi$ term by parts. The boundary parameters are related to the bulk by 
\begin{align}
\m =\frac{ (K-d)(d-1)}{8\pi Gd} \,,\qquad \l = \f{4\pi G}{d}  \,.\label{mudef}
\end{align}
Furthermore, the matter action when moved to the fiducial metric will introduce a Wess-Zumino anomaly action: $I_m[g]=I_m[\tilde{g}]+I_{WZ}[\Phi,\tilde{g}]$. The stress tensor $\tilde{t}_{\mu\nu}$ is related to $t_{\m\n}$ through $t_{\m\n} = e^{(2-d)\Phi}\tilde{t}_{\m\n}$. More explicitly it is found by taking $-\frac{2}{\sqrt{\tilde{g}}}\frac{\delta }{\delta\tilde{g}^{\mu\nu}}$ of every term above except the cosmological constant term, $\int d^d x \sqrt{\tilde g} \m e^{d\Phi}$.

In odd dimensions we have no conformal anomaly and therefore no $I_{WZ}$ term. In even dimensions our matter theory has a conformal anomaly and a nontrivial $I_{WZ}$. As in the 2d theory  \cite{Allameh:2025gsa}, the matter anomaly is equal and opposite to the anomaly of $I_{WZ}$, which gives vanishing net anomaly. In 2d, $I_{WZ}$ combines with the cosmological constant term to give Liouville theory -- here as well those two terms can be combined to give a higher-dimensional version of Liouville theory, first proposed by Levy and Oz in \cite{Levy:2018bdc}.

Interestingly, this theory at $\lambda = 0$ was studied in \cite{Antoniadis:1991fa} when analyzing Einstein gravity with cosmological constant coupled to a conformal field theory, in the conformal mode sector. There, the Euclidean Lagrangian is given by $-(R - 2\Lambda)$ -- decomposing $R$ using the fiducial metric gives the $\tilde{R} + (d-1)(d-2)(\tilde\nabla \Phi)^2$ above, the cosmological constant term $-2\Lambda$ gives the $\mu e^{d\Phi}$ term, and the conformal matter action gives the $I_m$ and $I_{WZ}$ terms. It now appears as the \emph{boundary} effective action for a bulk theory of Einstein gravity with negative cosmological constant in AdS.

We can write the equation of motion for $\Phi$ coming from our postulated action. A careful derivation of the equation of motion is given in Appendix \ref{eomwithanomaly}. Here we argue for it in a heuristic manner, using the fact that 
\begin{equation}\label{Lttbarconst}
I_{WZ}+\int d^dx\sqrt{\tilde g}\int^\l d\bar\l\,\left(\tilde t_{\m\n} \tilde t^{\m\n} - \f{1}{d-1}(\tilde t^\m_\m)^2\right) e^{-d\Phi} \equiv \int d^dx\sqrt{\tilde g}\,\mathcal{L}(\l e^{-d\Phi})\,,
\end{equation}
meaning the deforming operator integrates to a function of $\l e^{-d\Phi}$. Ignoring the derivative-of-$\Phi$ terms, we can trade a $\Phi$ derivative for a $\lambda$ derivative to get
\be\label{variationttbarheuristic}
\f{\delta}{\delta \Phi(x)}\left(I_{WZ}+\int d^d y\sqrt{\tilde{g}}  \int^\l d\bar\l\, \tilde t\tilde{\bar{t}}e^{-d\Phi}(y) \right)= -d \l\sqrt{\tilde{g}}\, \tilde t\tilde{\bar{t}}(\l)e^{-d\Phi}(x),
\ee
where $\tilde{t}\tilde{\bar{t}}=\left(\tilde{t}_{\m\n}\tilde{t}^{\m\n} - \f{1}{d-1}(\tilde{t}^\m_\m)^2\right)$ and we used the fact that $I_{WZ}$ is independent of $\lambda$. The $\Phi$ derivative of the rest of the terms in the action is straightforward.
This gives the equation of motion
\be\label{eomfirst}
\f{e^{(d-2)\Phi}}{16\pi G}  \left( -\tilde{R} + 2(d-1) \tilde\Box \Phi + (d-2)(d-1) (\tilde\nabla \Phi)^2\right)+d \m e^{d\Phi} - d \l\, \tilde t\tilde{\bar{t}} e^{-d\Phi} = 0\,.
\ee
In Appendix \ref{eomwithanomaly}, it is shown that \eqref{variationttbarheuristic} is true even when the terms with derivatives of $\Phi$ are accounted for. 
Equation \eqref{eomfirst} is the same as the bulk (radial) Hamiltonian constraint \eqref{Hconstraint2}. To see this, we trade the fully physical $t\bar{t}$, computable from the bulk, to the fully fiducial $\tilde t\tilde{\bar{t}}$ as (we use $t_{\m\n} =\f{1}{8\pi G}\left( K_{\m\n} - K g_{\m\n} + (d-1) g_{\m\n}\right)$ and $t\bar{t} = t_{\m\n} t^{\m\n} - \f{1}{d-1} (t^\m_\m)^2$)
\be\label{ttfidphy}
\tilde t\tilde{\bar{t}} = e^{2d\Phi} t\bar{t} = \f{e^{2d\Phi}}{64\pi^2 G^2}\left(K_{\m\n}K^{\m\n} - K^2 + K(2d-2) + d(1-d)\right).
\ee
Recall that, from the bulk perspective, the induced metric on the boundary is the physical metric. We further use {\eqref{KintermsofT} to write}
\be
K_{\m\n}K^{\m\n} = 64\pi^2 G^2 \tilde{T}_{\m\n}^{CBC} \tilde{T}^{\m\n}_{CBC} e^{-2d\Phi} + K^2/d\,.
\ee
Dividing \eqref{eomfirst} by $d-1$ and using the dictionary \eqref{mudef} gives
\be\label{eomsecond}
\f{e^{(d-2)\Phi}}{16\pi G} \left(-\f{\tilde{R}}{d-1} + 2\tilde \Box \Phi + (d-2) (\tilde\nabla \Phi)^2\right)+\f{(K^2-d^2)}{16\pi G d}e^{d\Phi} - \f{4\pi G}{d-1} \tilde{T}_{\m\n}^{CBC} \tilde{T}^{\m\n}_{CBC} e^{-d\Phi}=0\,.
\ee
This is precisely \eqref{Hconstraint2}. For a similar perspective in relating the bulk Hamiltonian constraint to a boundary theory, see \cite{Callebaut:2025thw}.

\subsubsection*{CBC stress tensor from boundary theory}
Here we write the equation relating the stress tensor $\tilde{t}_{\m\n}$ that appears in our boundary deformation directly to the bulk CBC stress tensor $\tilde{T}_{\m\n}^{CBC}$. We have the relations 
\be\label{stress2}
\begin{aligned}
    \tilde{t}_{\m\n} &=e^{(d-2)\Phi}t_{\m\n} = \f{e^{(d-2)\Phi}}{8\pi G} (K_{\m\n} - K g_{\m\n} + (d-1) g_{\m\n})\,, \\
    \tilde{T}_{\m\n}^{CBC} &= \f{e^{(d-2)\Phi}}{8\pi G}\left(K_{\m\n} - \f 1 d K g_{\m\n}\right).
\end{aligned}
\ee
The former equation is the Brown-York stress tensor with Dirichlet boundary conditions and no curvature counterterms, $t_{\m\n}$, moved to the fiducial metric to give $\tilde{t}_{\m\n}$, whereas the latter is the conformal Brown-York stress tensor (varying with respect to the fiducial metric), computed via an action suitable for conformal boundary conditions. We call the latter the CBC stress tensor. Combining them, we get
\be\label{tcbctosmallttilde}
\tilde{T}_{\m\n}^{CBC} = \tilde{t}_{\m\n} +e^{(d-2)\Phi} \f{(K-d)(d-1)}{8\pi Gd} \, g_{\m\n}\,.
\ee
We see that the CBC stress tensor takes our stress tensor $\tilde{t}_{\m\n}$ and adds to it a term corresponding to the stress tensor coming from the $\m e^{d\Phi}$ term, using \eqref{mudef}. The simplicity of this relation is because $\tilde{t}_{\m\n}$ has already eliminated all the curvature counterterms, so to make the action agree with the one used to calculate the CBC stress tensor all we have to add is the $\m e^{d\Phi}$ term, which is the only remaining term distinguishing Dirichlet from conformal boundary conditions. From the boundary theory point of view, the stress tensor $\tilde{T}_{\m\n}^{CBC}$ is the stress tensor of the entire theory. 
\subsection*{Redefining the Liouville mode}
The kinetic term $(\tilde\nabla\Phi)^2 e^{(d-2)\Phi}$ in the boundary action \eqref{actiond} looks a little exotic. The term $\tilde\nabla\Phi$ has engineering mas dimension one, since $(\tilde\nabla\Phi)^2$ appears summed with $\tilde{R}$, which has mass dimension two. So the factor $e^{(d-2)\Phi}$ should be thought of as gravitational dressing that makes $(\tilde\nabla\Phi)^2$  marginal. Let us restore the AdS length scale $\ell$ in this subsection and define 
\begin{equation}
    \chi=\zeta\,e^{\frac{d-2}{2}\Phi},\quad \zeta^2 =\frac{(d-1)\ell}{2\pi G(d-2)^2}.
\end{equation}
The field $\chi$ is constrained to be on the positive real line, $\chi > 0$. Since we will focus on real $\Phi$ saddles, we will always be in the $\chi > 0$ region. Now our Lagrangian becomes 
\be
\mathcal{L} = \mathcal{L}_m +\mathcal{L}_{WZ}-\f{1}{2}\left( \tilde\nabla_\a \chi \tilde\nabla^\a \chi+  \xi \chi^2 \tilde{R} \right)+\frac{\m}{\zeta^{\frac{2d}{d-2}}} \chi^{\f{2d}{d-2}} + \zeta^{\frac{2d}{d-2}}\int^\lambda d\bar{\l} \,\tilde t \tilde{\bar{t}}\chi^{-\f{2d}{d-2}}\,,
\ee
where $\xi = (d-2)/(4(d-1))$. The relative coefficient between the kinetic term and the $\chi^2 \tilde{R}$ term is precisely the value needed for conformal invariance. The engineering dimension is given by
\be
[\chi^p] = \f{p(d-2)}{2} .
\ee
We see that in the $\chi$ variable we have $[(\tilde\nabla\chi)^2] = d$, so the dressed kinetic term from before is indeed marginal. The same counting applies to the deformed theory: The
deformation enters through $\zeta^{\frac{2d}{d-2}}\int^\lambda d\bar\lambda\,\tilde t\bar{\tilde t}\,\chi^{-\f{2d}{d-2}}$,
where $[\tilde t\bar{\tilde t}]=2d$  and $[\chi^{-\frac{2d}{d-2}}]=-d$, so the deformation is classically marginal. Due to the overall $1/G$ in the action, it is exactly marginal at large $N$ (small $G$). Consequently the full theory is classically conformally invariant. One sharp difference from the 2d case emerges: whereas the cosmological constant term $\mu e^{2\Phi}$ in 2d does not spoil conformal invariance quantum mechanically (at order $1/c$), here we see that the cosmological constant term becomes $\mu\chi^{2d/(d-2)}$, which is known to flow quantum mechanically (at order $1/N$). However, this could be corrected by the $\tilde t \tilde{\overline{t}}$ term, in a manner similar to how the $\chi^6$ flow in the $O(N)$ vector model leads to a line of fixed points upon inclusion of a Chern-Simons sector \cite{Aharony:2011jz}. Importantly, the relevant coupling of this theory is $\mu \lambda$, just as in 2d, so it does not make sense to shut off the $\tilde t \tilde{\overline{t}}$ term and study the (non-)marginality of the $\chi^{2d/(d-2)}$ term directly. A less direct way to say it is that shutting off the $\tilde t \tilde{\overline{t}}$ deformation corresponds to going to the AdS boundary, for which $K \rightarrow d$ and so $\mu\rightarrow 0$. 

\subsection{Higher-dimensional Liouville sector}\label{higherdliouville}
In this subsection we show that the anomaly and cosmological constant part of our boundary theory, \eqref{actiond}, can be described as the higher-dimensional Liouville theory of Levy and Oz \cite{Levy:2018bdc}. In the same way that 2d Liouville theory adds an exponential potential to the Wess-Zumino anomaly action, Levy and Oz add an exponential potential to the higher-dimensional Wess-Zumino anomaly action. They propose this as a higher-dimensional generalization of Liouville theory. (The paper \cite{Kislev:2022emm} reviews the construction and further proposes an odd-dimensional, nonlocal counterpart; the papers \cite{Levy:2018xpu, Levy:2019tjl} provide supersymmetric generalizations in $d=4$. See \cite{https://doi.org/10.1112/jlms.70003} for some mathematical detail and references. Important older work includes \cite{Antoniadis:1991fa, Antoniadis:1992xu, Antoniadis:1995dy}.) These theories are non-unitary and argued to be conformally invariant. Both features can be seen by working at $\Phi \rightarrow -\infty$, where the exponential potential can be ignored. In that case, when placing the theory on flat space, we have Lagrangian $\Phi \Box^{d/2} \Phi$. Such theories are conformally invariant and lack reflection positivity, see e.g. \cite{Osborn:2016bev, Brust:2016gjy}. There are subtleties in defining the theory with cosmological constant included rigorously; while the rigorous construction of spacelike Liouville theory in two dimensions has been a rich and fruitful area of research \cite{Chatterjee:2024phq}, that of timelike Liouville theory is ongoing \cite{Chatterjee:2025yzo,Chatterjee:2026zmb, Chatterjee:2026dgb, Guillarmou:2023exh,Usciati:2025cdn,Cercle:2026ihl}.

As explained in Appendix \ref{cfts}, for a holographic CFT, the anomaly action is given by\footnote{It is important to note that the scheme in which \eqref{iwzgjms} is written is not the same as the scheme for the $I_{WZ}$ term in \eqref{actiond}. This difference in schemes leads to a total derivative difference in the expressions for the anomalies. In particular in $d=4$ the difference in the anomaly will be a $\square R$ term that can be attributed to an $R^2$ counterterm added to the boundary action.}
\begin{equation}\label{iwzgjms}
    I_{WZ}[\Phi,\tilde{g}]=\frac{(-1)^{\frac{d}{2}}}{2^{d+1}\pi G\left(\Gamma\left[\frac{d}{2}\right]\right)^2}\int d^dx\sqrt{\tilde{g}}\left(\Phi \tilde{Q}_d+\frac{1}{2}\Phi\tilde{P}_d\Phi\right),
\end{equation}
where $\tilde P_d$ is the critical GJMS operator and $\tilde Q_d$ is the critical Branson $Q$ curvature, both of which are normalized as in Appendix~\ref{cfts}.
This, together with the cosmological constant term $\int d^dx\sqrt{\tilde g}\,\mu\, e^{d\Phi}$ in \eqref{actiond}, is precisely the higher-dimensional Liouville theory of~\cite{Levy:2018bdc}. On a background metric $\tilde g$ their action reads
\begin{equation}\label{LOaction}
    I_L[\phi,\tilde g]=\frac{d}{2\vol[S^d](d-1)!}\int d^dx\sqrt{\tilde g}\left(\phi\tilde P_d\phi+2\mathcal{Q}\,\tilde Q_d\,\phi+\frac{2}{d}\,\vol[S^d](d-1)!\,\mu\,e^{db\phi}\right),
\end{equation}
where $\mathcal{Q}$ and $b$ are parameters of the theory.

Using $\vol[S^d](d-1)!=(4\pi)^{\frac d2}\Gamma[\frac d2]$ and setting
\begin{equation}\label{LOmap}
    \Phi=b\,\phi\,,
\end{equation}
we find
\begin{equation}\label{WZisLO}
    I_{WZ}[\Phi,\tilde g]+\int d^dx\sqrt{\tilde g}\,\mu\, e^{d\Phi}=I_L[\phi,\tilde g]\,,
\end{equation}
provided
\begin{equation}\label{LOparams}
    b^2=(-1)^{\frac d2}\,\frac{4\left(\frac d2\right)!\,G}{\pi^{\frac d2-1}}\,,\qquad \mathcal{Q}=\frac{1}{b}\,.
\end{equation}
The first condition matches the kinetic terms and the second one matches the terms linear in $\Phi$. Notice that this value of $\mathcal{Q}$ is just the classical value. It is worth noting that for $d=2$, \eqref{LOparams} gives $b^2=-4G=-6/c_m$ and we recover the timelike Liouville sector of~\cite{Allameh:2025gsa}.

\section{Boundary thermal partition function  $Z[S^1\times \mathbb{T}^{d-1}]$}\label{hottorusZ}
The torus partition function computed from the bulk is given by \eqref{toruspf}. We now derive this result from the boundary theory. We will use the form of the boundary action \eqref{bndryraw}, which using the bulk-boundary dictionary \eqref{mudef} can be written as
\begin{align}
    I=I_m[g] -\sum_{n=1,n\neq \f{d}{2}}^{\infty}I_{ct}^{(n)} + \int d^d x \sqrt{g}\,\mu  + \int d^d x \sqrt{g} \int_0^\l d \bar\l \, X(\bar{\lambda}).\label{bdyacttor}
\end{align}
The boundary metric, in physical and fiducial frames, is given by 
\begin{align}
    ds^2&=d\tau^2+d\mathbb{T}_{d-1},\qquad\quad\,\, \tau\sim\tau+\beta.  \label{torphfr0}\\
        &=e^{2\Phi}(d\tilde\tau^2+d\tilde{\mathbb{T}}_{d-1}),\quad \tilde{\tau}\sim\tilde{\tau}+\tilde{\beta}.
    \label{torphfr}
\end{align}
These relations imply 
\begin{align}
    \beta=e^\Phi \tilde{\beta},\quad \text{Vol}[\mathbb{T}_{d-1}]=e^{(d-1)\Phi}\text{Vol}[\tilde{\mathbb{T}}_{d-1}]\,.\label{phyfidtor}
\end{align}
Since the manifold $S^1\times \mathbb{T}^{d-1}$ is flat, the counterterms in \eqref{bdyacttor} play no role. Furthermore, the deformation operator $X$ in \eqref{xoperator2} is given by 
\begin{align}
    X=t\bar{t}=t_{\m\n}t^{\m\n} - \f{1}{d-1} \left(t^\m_\m\right)^2.\label{xoptor}
\end{align}
The action \eqref{bdyacttor} written in terms of the fiducial frame variables is given by 
\begin{align}
    I=I_m[\tilde{g}]+I_{WZ}[\Phi, \tilde{g}]  + \int d^d x \sqrt{\tilde g}\,\mu e^{d\Phi} + \int d^d x \sqrt{\tilde g} \int_0^\l d \bar\l \, \tilde{t}\bar{\tilde{t}}\,e^{-d\Phi}\,.\label{bdyacttor2}
\end{align}
Our goal is to compute the on-shell action in the saddle point approximation for $\Phi$. To do so, we need an explicit expression for the deformation operator $\tilde{t}\tilde{\bar{t}} = e^{2d\Phi} t\bar t$. We first obtain $t\bar{t}$, which deforms the theory on the physical torus \eqref{torphfr0}. We will do this by taking an appropriate $\lambda$ derivative of the deformed partition function.  Given a seed CFT on the physical torus, we calculate the deformed partition function using the integral transform \cite{Hartman:2018tkw} 

\begin{equation}
\begin{aligned}
    Z_{\text{def}}({\beta},\lambda)&=\int_0^\infty d\beta'\frac{{\beta}}{\beta'^{\frac{3}{2}}\sqrt{-8\pi\hat{\lambda}}}e^{\frac{({\beta}-\beta')^2}{8\beta'\hat{\lambda}}}Z(\beta'),\\
\hat{\lambda}&=\frac{\lambda d}{2(d-1)\text{Vol}[\mathbb{T}_{d-1}]}\,,\qquad 
    \lambda=\frac{4\pi G}{d},\label{hatldef}
\end{aligned}
\end{equation}
   where $Z(\beta')$ is the partition function of the seed theory, with physical temperature $\beta'^{-1}$. (Convergence of the integral above requires a contour in the complex $\hat\lambda$ plane --  since we will only work at the saddle point approximation we do not need to worry about the details.)
The value of the seed CFT partition function is given by the Cardy-like formula, see for example \cite{Allameh:2024qqp,Banihashemi:2025qqi}
\begin{align}
    \log Z(\beta')=\frac{c_0\text{Vol}[\mathbb{T}_{d-1}]}{\beta'^{d-1}},\quad  c_0= \frac{1}{4 Gd }\left(\frac{4\pi}{d}\right)^{d-1}.\label{undefpf}
\end{align}
The constant $c_0$ here is \eqref{wilsonc0} in the limit $K \rightarrow d$. The $\lambda$ dependence of the deformed CFT can be obtained by using the above expression in \eqref{hatldef} to compute the $\beta'$-integral. We will compute the integral by saddle point, with the saddle point equation for $\beta'$  given by 
\begin{align}
    \beta'^2-{\beta}^2-4c_0d\lambda \beta'^{2-d}=0.\label{beta0ssad}
\end{align}
Note that we have ignored the prefactor in the integral transform in \eqref{hatldef}, which is justified in the saddle-point limit $G\rightarrow 0$. 
Solving the above equation to get $\beta'$ as a function of $\lambda$ is not straightforward for general $d$. We can nevertheless obtain the deformation operator as follows. Let us note that the saddle-point value of $Z_{\text{def}}$, denoted $Z_{*\text{def}}$, is given by 
\begin{align}
    \log Z_{*\text{def}}(\beta,\lambda,\beta'_* )= \text{Vol}[\mathbb{T}_{d-1}]\left(\frac{({\beta}-\beta_*')^2(d-1)}{4\beta_*'{\lambda}d}+\frac{c_0}{\beta_*'^{d-1}}\right)
\end{align}
where $\beta_*'$ is the saddle point value of $\beta'$. The deformation operator $t\bar{t}$ is  
\begin{align}
   {t}{\bar{t}}(\lambda)&=-\frac{1 }{{\beta}\text{Vol}[\mathbb{T}_{d-1}]}\frac{d\log Z_{*\text{def}}}{d\lambda}\nonumber\\
    &=-\frac{1 }{{\beta}\text{Vol}[\mathbb{T}_{d-1}]}\left(\frac{\del}{\del{\lambda}}\log Z_{*\text{def}} +\frac{\del\beta_*'}{\del{\lambda}}\frac{\del}{\del\beta_*'}\log Z_{*\text{def}}   \right)\nonumber\\
    &=\frac{(d-1)({\beta}-\beta_*')^2  }{4d\,{\beta}\,\beta_*'\,{\lambda}^2}\label{ttbarinlao}
\end{align}
In the above, the second line follows by noting that the total dependence on $\lambda$ of the deformed partition function comes from the explicit dependence, as well as the implicit dependence through the value of the saddle point for $\beta'$. In obtaining the last line, we used the fact that the second term in the second line vanishes due to the saddle point equation for $\beta'$. We will drop the subscript $*$ from now on to keep the notation simple.

Moving to fiducial variables, we have 
\begin{align}
\tilde t \tilde{\bar{t}}(\lambda) = e^{2d\Phi} t\bar{t}(\lambda)
   &=\frac{(d-1)(\tilde{\beta}-\tilde\beta')^2 e^{2d\Phi}}{4d\tilde{\beta}\tilde\beta'{\lambda}^2},\label{ttbartor}
\end{align}
and the saddle point equation for $\b'$ \eqref{beta0ssad} becomes
\begin{align}
      {\lambda}e^{-d\Phi}=\frac{(\tilde\beta'^2-\tilde{\beta}^2)\tilde\beta'^{d-2}}{4c_0d}.\label{lasadpt}
\end{align}
Using \eqref{ttbartor}, $\tilde{R}=0$, and restricting to constant $\Phi$, the saddle-point equation for $\Phi$  \eqref{eomfirst} becomes 
\begin{align}
    {{\mu}}{\lambda}d-\frac{(d-1)}{4}\frac{(\tilde{\beta}-\tilde{\beta}')^2}{\tilde{\beta}\,\tilde{\beta}'\,}=0.\label{mhatbest}
\end{align}
This equation therefore gives a much simpler (quadratic) equation for $\tilde\beta'$, the solutions to which are
\begin{align}
    \tilde{\beta}'=\tilde{\beta}\left(\sqrt{\frac{\mu{{\lambda}}d}{(d-1)}+1}\pm\sqrt{\frac{\mu{{\lambda}}d}{(d-1)}}\right)^2.
    \label{betastsol}
\end{align}
We can plug this into the saddle-point equation for $\tilde{\b}'$, which we use to solve for $\Phi$: 
\begin{align}
    e^{-d\Phi}&=\frac{\tilde{\beta}^d}{4c_0d\lambda}\left(\left(\sqrt{\frac{\mu{{\lambda}}d}{(d-1)}+1}\pm \sqrt{\frac{\mu{{\lambda}}d}{(d-1)}}\right)^4-1\right) \left(\sqrt{\frac{\mu{{\lambda}}d}{(d-1)}+1}\pm \sqrt{\frac{\mu{{\lambda}}d}{(d-1)}}\right)^{2d-4}.
   \label{phitorsol}
\end{align}
To fix the sign of the solution, we look at the limit $\mu\lambda\rightarrow 0$, which gives
\begin{align}
     e^{-d\Phi}&\simeq \pm\frac{\tilde{\beta}^d}{c_0}\sqrt{\frac{\mu}{\lambda d(d-1)}}.\label{phitorsign}
\end{align}
We see that for $\Phi$ to be real, we have to choose the $+$ sign above, and therefore in \eqref{betastsol}. 

Let's collect the terms to compute the full on-shell action. Since $\tilde{R} = 0$ and we restrict to constant-$\Phi$ saddles, $I_{WZ}$ and  $I_{ct}^{(n)}$ vanish.  The remaining terms in the action \eqref{bdyacttor2} give 
\begin{align}
    I=&I_m[\tilde{g}]+\int d^dx\sqrt{\tilde{g}}\,\mu \,e^{d\Phi}+\int d^dx\sqrt{\tilde{g}}\int_0^\lambda d{\bar{\lambda}}\,\tilde{t}\tilde{\bar{t}}(\bar\lambda)\,e^{-d\Phi}\nonumber\\
    =&I_m[\tilde{g}]+\text{Vol}[\tilde{\mathbb{T}}_{d-1}]\tilde{\beta}\,\left(-\frac{c_0 (d-1)  (\tilde{\beta}-\tilde{\beta}') \tilde{\beta}'^{1-d}}{\tilde{\beta} (\tilde{\beta}+\tilde{\beta}')}-\frac{1}{\text{Vol}[\tilde{\mathbb{T}}_{d-1}]\tilde{\beta}}\int_0^\lambda d\bar{\lambda}\frac{d}{d\bar{\lambda}}\log Z_{\text{def}}\right)\nonumber\\
    =&\text{Vol}[\tilde{\mathbb{T}}_{d-1}]\tilde{\beta}\,\left(-\frac{c_0 (d-1)  (\tilde{\beta}-\tilde{\beta}') \tilde{\beta}'^{1-d}}{\tilde{\beta} (\tilde{\beta}+\tilde{\beta}')}+\frac{c_0 \tilde{\beta}'^{1-d} (\tilde{\beta} (d-2)-\tilde{\beta}' d)}{\tilde{\beta} (\tilde{\beta}+\tilde{\beta}')}\right)\nonumber\\
    =&-c_0\text{Vol}[\tilde{\mathbb{T}}_{d-1}]{  \tilde{\beta}'^{1-d}}.
    \label{ibdy2}
\end{align}
The steps involved in the above calculation warrant an explanation. The integral involving $\mu$ is simplified by noting that $\mu$ is a constant and substituting its value using \eqref{mhatbest} and \eqref{lasadpt}. For the second integral involving the deformation operator, we used \eqref{ttbartor} and \eqref{ttbarinlao} along with \eqref{phyfidtor} to rewrite the integral as a total derivative. In going from the second line to the third line, the upper limit of the integral is obtained from \eqref{hatldef} and expressed in terms of fiducial variables. For the lower limit we used the fact that $Z_\text{def}(\lambda=0)$ is just the partition function of the undeformed  theory and so $\log Z_{\text{def}}(\lambda=0)=-I_{m}[\tilde{g}]$. Using the solution for $\tilde{\beta}'$ and the dictionary \eqref{mudef}, the value of the on-shell action becomes 
\begin{align}
  -\log Z_{\text{bdy}}=   I=&-\frac{1}{4dG}\left[\frac{4\pi}{d^2}\left( {K-\sqrt{K^2-d^2}}\right)\right]^{d-1}\frac{ \text{Vol}[\tilde{\mathbb{T}}_{d-1}]}{\tilde{\beta}^{d-1}}.\label{Ios}
\end{align}
This correctly reproduces the bulk result for the partition function \eqref{toruspf} in the case of vanishing angular velocity. The angular velocity factors can be obtained by an appropriate boost \cite{Shaghoulian:2015lcn, Allameh:2024qqp}.

\section{Boundary thermal partition function  $Z[S^1 \times S^{d-1}]$}
\label{hotsphereZ}
In this section we shall reproduce, from the  boundary theory, the leading and first subleading Wilson coefficients of the bulk thermal effective action  with the boundary topology $S^1\times S^{d-1}$, namely  \eqref{s1sd1bulk}-\eqref{wilsonc1}. 
The boundary action is  given by \eqref{bdyacttor} with the appropriate $X$ operator that we shall obtain below. The computation of this deformation operator will mirror that of the torus {in the previous section}.

We consider the theory defined on the background
\begin{align}
    ds^2=d\tau^2+r_c^2d\Omega_{d-1}^2,\quad \tau\sim \tau+\beta\,.\label{s1sd1ph}
\end{align}
The relation between the seed and the deformed theories is encapsulated in terms of the following integral transform (see Appendix \ref{s1sd1ker} for the derivation of this result)
\begin{align}
    Z_{\text{def}}(\beta,\lambda)&=\int d\beta' \frac{\beta}{{{\beta}'^{\frac{3}{2}}}\sqrt{-8\pi\hat{\lambda}}}\,\exp{{\frac{(\beta'-\beta)^2}{8\hat{\lambda}\beta'}+\frac{(\beta'-\beta)}{4\hat{\lambda}}a\hat{\lambda}^{\frac{2}{d}}}}\,Z(\beta')\label{zdefkers1sd12},
    \end{align}
with
\begin{align}
     \hat{\lambda}&=\frac{\lambda d}{2(d-1)r_c^{d-1}\text{Vol}[S^{d-1}]}\,,\qquad a =\frac{(d-2)d\alpha_d}{r_c^2}\left(\frac{ d}{2(d-1)r_c^{d-1}\text{Vol}[S^{d-1}]}\right)^{-\frac{2}{d}}.
\end{align}
 To obtain the deformed partition function $Z_{\text{def}}(\beta,\lambda)$, we use the explicit form of the undeformed/asymptotic partition function \cite{Banihashemi:2025qqi,Jensen:2012jh,Banerjee:2012iz, Benjamin:2023qsc}. Note that the kernel as written above in \eqref{zdefkers1sd12} is exact only for $d\leq 4$. For $d>4$, it receives corrections from higher curvature counterterms, as elucidated in Appendix \ref{s1sd1ker}. However, these extra contributions are not relevant in computing the thermal partition function to the first subleading order in a high-temperature expansion, so we will set all these higher counterterms to zero. This means that our kernel is now exact for any $d$. It also suffices to retain the undeformed partition function to the first subleading order in the high-temperature expansion:
\begin{align}
    Z(\beta')&\simeq \exp\left(\frac{p_0}{\beta'^{d-1}}+\frac{p_1}{\beta'^{d-3}} \right)\,,
\end{align}
with coefficients
\begin{align}
    p_0=\frac{r_c^{d-1}\text{Vol}[S^{d-1}]}{16\pi G}\left(\frac{4\pi}{d}\right)^d\,,\qquad 
    p_1=-\frac{r_c^{d-3}\text{Vol}[S^{d-1}]}{16\pi G}(d-1) \left(\frac{4\pi}{d}\right)^{d-2}\,. 
   \label{zbetp}
\end{align}
We will evaluate \eqref{zdefkers1sd12} in the saddle-point approximation; the saddle equation is given by
\begin{align}
    \frac{1}{8 \hat{\lambda}}\left(2 a \hat{\lambda}^{2/d}-\frac{\beta ^2}{\beta'^2}+1\right)-\frac{(d-1)p_0}{\beta'^{d}}-\frac{(d-3)p_1}{\beta'^{d-2}}=0\,.\label{bdyeqn2}
\end{align}
This is an order-$d$ algebraic equation, although we will not need a closed-form solution. Following the same logic as in the case of the torus,  see \eqref{ttbarinlao} and the discussion around it, the $X$ operator is given  by 

\begin{align}
   X
    &=-\frac{1}{{\beta}r_c^{d-1}\text{Vol}[S^{d-1}]}\frac{\del}{\del{\lambda}}\log Z_{\text{def}}\nonumber\\
     &=\frac{(d-1)(\beta'-\beta ) \left(d (\beta'-\beta)+2 d\alpha_d (d-2)^2 \beta' {\lambda}^{2/d}r_c^{-2}\right)}{4 \beta \beta' d^2 \lambda^2 }.\label{ttbardefexp}
\end{align}
The above gives the dependence of the $X$ operator on $\lambda$, 
the dependence being both explicit and implicit through the dependence on the saddle point value for $\beta'$. To obtain the quantities in the fiducial frame, we transform the theory on the physical metric \eqref{s1sd1ph} to the fiducial metric by taking $r_c^2$ as the overall Weyl factor and furthermore taking $r_c=e^\Phi$:
\begin{align}
    ds^2=e^{2\Phi}(d\tilde{\tau}^2+d{\Omega}_{d-1}^2),\quad \tilde{\tau}\sim\tilde{\tau}+\tilde{\beta}.\label{metgauge}
\end{align}
Thus, the  inverse conformal temperature $\tilde{\beta}$ is related to the inverse temperature defined in the physical frame by
\begin{align}
    \beta=e^\Phi\tilde{\beta}.\label{beinbtilde}
\end{align}
The deformation operator \eqref{ttbardefexp} in terms of fiducial variables becomes
\begin{align}
    X=\frac{(d-1)(\tilde\beta'-\tilde\beta ) \left(d (\tilde\beta'-\tilde\beta)+2 d\alpha_d (d-2)^2 \tilde\beta' {\lambda}^{2/d}e^{-2\Phi}\right)}{4 \tilde\beta \tilde\beta' d^2 \lambda^2 }.\label{ttbarfid}
\end{align} 
 The parameter $\tilde{\b}'$ is the  inverse conformal temperature defined at asymptotic infinity; it is what is ordinarily called the inverse temperature in AdS/CFT. The saddle point equation \eqref{bdyeqn2}, written explicitly in terms of the fiducial quantities, becomes 
\begin{align}
     \frac{1}{4 {\lambda}d}\left(2 d(d-2)\alpha_d\lambda^{\frac{2}{d}}e^{-2\Phi} -\frac{\tilde\beta ^2}{\tilde\beta'^2}+1\right)-\frac{e^{-d\Phi}}{16
     \pi G}\left(\frac{4\pi}{d\tilde{\beta}'}\right)^d\left(1-\frac{d^2(d-3)}{(4\pi)^2}{\tilde{\beta}'^2}\right)=0.\label{bdyeqn2fid}
\end{align}
 Having obtained the deformation operator, we now turn towards the saddle point approximation for $\Phi$. Restricting the saddle point equation \eqref{eomfirst} to constant saddles, we have
\begin{align}
  -\frac{\tilde{R}}{16 \pi Gd}e^{-2\Phi}+\,\mu \,-{\lambda}\,\tilde{t}\tilde{\overline{{t}}}e^{-2d\Phi}=0.\label{bdyeqn1}
\end{align}
The operator $\tilde{t}\tilde{\bar t}$ can be expressed in terms of the operator $X$ as in \eqref{xoperator2}. Since we ignore quadratic and higher counterterms this gives
\begin{align}
    \tilde{t}\tilde{\overline{{t}}}e^{-2d\Phi}=t\bar t=X=\frac{(d-1)(\tilde\beta'-\tilde\beta ) \left(d (\tilde{\beta}'-\tilde\beta)+2 d\alpha_d (d-2)^2 \tilde\beta' {\lambda}^{2/d}e^{-2\Phi}\right)}{4 \tilde\beta \tilde\beta' d^2 \lambda^2 }\,.\label{ttbarsphful}
\end{align}

The coupled equations \eqref{bdyeqn2fid} and \eqref{bdyeqn1} need to be solved for two variables $\tilde{\beta}',\Phi$.  Solving these exactly is not pragmatic as they are coupled algebraic equations of order $d$. Since we are interested in the high temperature limit $\tilde{\beta}\rightarrow 0$, it suffices to solve for the variables perturbatively, with the inverse temperature $\tilde\beta$ as the perturbation parameter. Thus, we  take the following ansatz for the functions, 

\begin{align}
    \tilde{\beta}'&=\tilde{\beta}\sum_{i=0}b_i \tilde{\beta}^i,\\
    e^{\Phi}&=\frac{1}{\tilde\beta}\sum_{i=0}w_i\tilde{\beta}^i.\label{ttbarsphexp}
\end{align}
By locality, the leading behavior $\tilde{\b} \rightarrow 0$ is fixed by matching to the torus answer. In other words, the coefficients $b_0,w_0$ are those found from the torus calculation. (One can check, using the ansatz \eqref{ttbarsphexp} above, that the higher curvature counterterms' contribution to the thermal partition function is not relevant to the first subleading order in high-temperature expansion.)  Solving for the coefficients $b_i, w_i$ in the limit of $\tilde{\beta}\rightarrow 0$, we find
\begin{align}
    b_0&= \left(\sqrt{\frac{\mu{\lambda}d}{(d-1)}+1}\pm\sqrt{\frac{\mu{\lambda}d}{(d-1)}}\right)^2,\nonumber\\
    b_1&=0 ,  \nonumber\\
    b_2& = -\frac{ b_0^2(d-2) \left(1+2 (b_0-1)(d-2)d\alpha_d  {\lambda}^{2/d}\right)}{\left(b_0^2-1\right) d w_0^2},\nonumber\\
    w_0&=  \frac{4\pi}{d}\left(\frac{ b_0^{2-d}}{b_0^2-1}\frac{\lambda d}{4\pi G}\right)^{1/d},  \nonumber\\
    w_1&=0   ,\nonumber\\
    w_2&=-\frac{2 b_2 w_0}{b_0 d(b_0^2-1)}-\frac{2 \alpha_d b_0^2 (d-2) \lambda ^{2/d}}{\left(b_0^2-1\right) w_0}-\frac{b_0^2 (d-3) d w_0}{16 \pi ^2}-\frac{b_2 w_0}{b_0}.
    \label{bwcoeffs}
\end{align}
Having obtained the solution, we can now compute the on-shell action perturbatively. Starting from the action in the form written in \eqref{bdyacttor}, we get
\begin{align}
    I=\,&I_m[g] -I_{ct}^{(1)} + \int d^d x \sqrt{g}\,\mu  + \int d^d x \sqrt{g} \int_0^\l d \bar\l \, X(\bar{\lambda})\nonumber\\
    =\,&I_m[{g}]+\text{Vol}[S^{d-1}]{\tilde{\beta}}\left(-\frac{{\tilde{R}}}{16 \pi G(d-2)}\,e^{(d-2)\Phi}+\,\mu e^{d\Phi}
    -\frac{1}{\text{Vol}[S^{d-1}]\tilde{\beta}}\int_0^\lambda d{\bar\lambda}\,\frac{d}{d{\bar\lambda}}\log Z_{\text{def}}\right)\nonumber\\
    =\,&\text{Vol}[S^{d-1}]{\tilde{\beta}}\left(-\frac{{\tilde{R}}}{16 \pi G(d-2)}\,e^{(d-2)\Phi}+\,\mu e^{d\Phi}
    -\frac{1}{\text{Vol}[S^{d-1}]\tilde{\beta}}\log Z_{\text{def}}(\lambda)\right).
    \label{onshact}
\end{align}
The reasoning for the manipulations of the deformation operator above  are similar to the case of torus, see below \eqref{ibdy2}. In particular, in going to the second line from the first, we used the first equality in \eqref{ttbardefexp} to substitute for $X(\bar{\lambda})$. In going from the second line to the third, we used the fact that $\log Z_{\text{def}}(\lambda=0)=-I_m[g]$.
Noting that $\tilde{R}=(d-1)(d-2)$ and using the perturbative solution \eqref{bwcoeffs} (where we trade out $\mu$ for $b_0$),
we find 
\begin{align}
    I=&-\frac{\text{Vol}[S^{d-1}]}{16 \pi G}\left(\frac{4\pi}{d\,b_0 \tilde{\beta}}\right)^d \left[b_0  \tilde{\beta}\,+\left(\left(\frac{b_0^2-1}{b_0^2}\right)^{\frac{2}{d}-1}-1  \right) \frac{d^2(d-1)}{16\pi^2}(b_0\tilde{\beta})^3+\mathcal{O}{(\tilde{\beta}^{5})}\right].\label{iosalmfin}
\end{align}
Finally, to choose the sign for $b_0$ in \eqref{bwcoeffs}, we look at the limiting behavior of the coefficient $w_0$ near $K\rightarrow d$ :
\begin{align}
    w_0^d\simeq\pm \frac{1}{16\pi G}\left(\frac{4\pi}{d}\right)^d\sqrt{\frac{{\lambda}d(d-1)}{\mu}}.
\end{align}
Thus, for $w_0$ to match with the torus case, see \eqref{phitorsign} and the discussion below that, we need to take the positive sign in \eqref{bwcoeffs} for $b_0$. With this choice and using the value of $\mu$ in terms of the bulk parameters as given by \eqref{mudef}, we find 
\begin{align}
    b_0=\frac{d}{K-\sqrt{K^2-d^2}}.\label{b0}
\end{align}
For this value of $b_0$, the on-shell value of the boundary action becomes \begin{align}
     -\log Z_{\text{bdy}}=I=-\text{Vol}[S^{d-1}]\left(\frac{c_0}{\tilde{\beta}^{d-1}}-\frac{c_1\tilde{R}}{\tilde{\beta}^{d-3}}+\mathcal{O}(\tilde{\beta}^{5-d})\right),
\end{align}
with $c_0$ and $c_1$ given by \eqref{wilsonc0} and \eqref{wilsonc1}, and $\tilde{R}=(d-1)(d-2)$. Thus, we find that our boundary theory correctly reproduces the bulk result of the high temperature partition function.

\section{Boundary sphere partition function $Z[S^d]$}\label{sphereZ}
In this section we will calculate the sphere partition function in the boundary theory and see that we reproduce the same result as the bulk theory \eqref{logZgen}. The equation of motion for the Weyl mode $\Phi$ coming from the boundary action \eqref{actiond} is given by \eqref{eomfirst}
\be\label{eomfirst2}
\f{e^{(d-2)\Phi}}{16\pi G}  \left( -\tilde{R} + 2(d-1) \tilde\Box \Phi + (d-2)(d-1) (\tilde\nabla \Phi)^2\right)+d \m e^{d\Phi} - d \l\, \tilde t\tilde{\bar{t}} e^{-d\Phi} = 0\,.
\ee
We can write
\begin{equation}\label{ttildeintermsoftfull}
\tilde{t}_{\mu\nu}=\tilde{T}^{\text{full}}_{\mu\nu}-\mu \tilde{g}_{\mu\nu}e^{d\Phi},
\end{equation}
where $\tilde{T}^{\text{full}}_{\mu\nu}$ is the stress tensor of the full boundary theory \eqref{actiond}. We assume that the full stress tensor is isotropic, $\tilde{T}^{\text{full}}_{\mu\nu}=\frac{1}{d}\tilde{T}^{\text{full}\:\rho}_\rho\tilde{g}_{\mu\nu}$.  The isotropy together with the fact that the boundary theory has vanishing anomaly implies $\tilde{T}^{\text{full}}_{\mu\nu}=0$. Thus we can write \eqref{eomfirst2} as
\be\label{eomfirst3}
\f{(d-1)e^{(d-2)\Phi}}{16\pi G}  \left( -d + 2 \tilde\Box \Phi + (d-2) (\tilde\nabla \Phi)^2\right)+d \m e^{d\Phi} -d^2\lambda \mu^2 e^{d\Phi}+\f{d^3}{d-1}\lambda\mu^2e^{d\Phi} = 0\,,
\ee
where we used $\tilde{R}=d(d-1)$. For constant $\Phi$, we can solve this to find
\begin{equation}\label{phistar}
    \Phi=\frac{1}{2}\log\f{(d-1)^2}{16\pi G\mu(d\lambda\mu+(d-1))}\,.
\end{equation}
Setting $d=2$ gives the saddle found in \cite{Allameh:2025gsa}. We will use this saddle at the end of the calculations below to find the on-shell boundary action.

To compute the sphere partition function, it is better to use the boundary action in the form of \eqref{bndryraw}, rewritten using $g_{\m\n}=e^{2\Phi}\tilde{g}_{\m\n}$ and the dictionary \eqref{params}, to keep track of the cancellations that happen between the different terms:
\begin{align}\label{bndryinitial2}
	\begin{aligned}
		I &=I_m[\tilde{g}] +I_{WZ}[\Phi,\tilde{g}]-\sum_{n=2,n\neq \frac{d}{2}}^{\infty}I_{ct}^{(n)} -\frac{1}{16\pi G}\int d^dx \sqrt{\tilde{g}}\left(\frac{\tilde{R}}{d-2}+(d-1)(\tilde{\nabla}\Phi)^2\right)e^{(d-2)\Phi}\\&+\int d^d x \sqrt{\tilde{g}}\mu e^{d\Phi} + \int d^d x \sqrt{\tilde{g}} \int_0^\lambda d \bar{\l} \, X e^{d\Phi}\,.
	\end{aligned}
\end{align}
 For even dimension, the term $n = \frac{d}{2}$ in the sum is divergent so we left it off. Our first task is to construct the deformation term involving the $\bar{\lambda}$ integral of the $X$ operator \eqref{xoperator}. We start by assuming isotropy and homogeneity of the stress tensor $\tilde{T}_{\m\n}=e^{(d-2)\Phi}T_{\m\n}$, where $T_{\m\n}$ is the stress tensor of $I_m+\int d^dx\sqrt{g}\int d\bar{\lambda}X$. This implies 
 \begin{equation}\label{Tisotropic}
     \tilde{T}_{\mu\nu}=\omega_d \tilde{g}_{\mu\nu},
 \end{equation}
  for a constant $\omega_d$. Next we find an equation for the trace of $\tilde{T}_{\m\n}$. We can write the equation of motion, \eqref{eomfirst2}, for a constant $\Phi$ as:
 \begin{equation}
     -\f{e^{(d-2)\Phi}}{16\pi G}\tilde{R}+d\mu e^{d\Phi} -d\lambda \tilde{t}\tilde{\overline{t}} e^{-d\Phi}=0.
 \end{equation}
 In terms of the $X$ operator, \eqref{xoperator2}, we can write this as 
 \begin{equation}\label{eomphysical}
     -\f{e^{(d-2)\Phi}}{16\pi G}\tilde{R}+d\mu e^{d\Phi} -d\lambda Xe^{d\Phi}+\f{\alpha_d}{\lambda^{\f{d-2}{d}}e^{-(d-2)\Phi}}\sum^\infty_{n=2,n\neq \f{d}{2}}C_{\m\n}^{(n)}\tilde{g}^{\m\n}=0.
 \end{equation}
 With $\tilde{T}^{\text{full}}_{\m\n}=0$ on the sphere, \eqref{ttildeintermsoftfull} implies $\tilde{t}_{\m\n}=-e^{d\Phi}\mu\tilde{g}_{\m\n}$. Now using \eqref{smallt} we have $\tilde{t}_{\m\n}=\tilde{T}_{\m\n}+\frac{\alpha_d}{\lambda^{\f{d-2}{d}}e^{-(d-2)\Phi}}C_{\m\n}$, and we can write
 \begin{equation}\label{smallttrace}
\tilde{t}_\m^\mu=-d\m e^{d\Phi}=\tilde{T}^\m_\m+\f{\alpha_d}{\lambda^{\f{d-2}{d}}e^{-(d-2)\Phi}}\left(G_{\m\n}+\sum^\infty_{n=2,n\neq \f{d}{2}}C_{\m\n}^{(n)}\right)\tilde{g}^{\m\n},
 \end{equation}
 where we separated the $n=1$ term, the Einstein tensor, from $C_{\m\n}$ in \eqref{cexp}. Using the parameters \eqref{params} we rewrite \eqref{smallttrace} as
 \begin{equation}
     -\f{e^{(d-2)\Phi}}{16\pi G}\tilde{R}+d\mu e^{d\Phi}+\tilde{T}_\m^\m+\f{\alpha_d}{\lambda^{\f{d-2}{d}}e^{-(d-2)\Phi}}\sum^\infty_{n=2,n\neq \f{d}{2}}C_{\m\n}^{(n)}\tilde{g}^{\m\n}=0,
 \end{equation}
 where we used the fact that for a constant $\Phi$, $G_{\m\n}\tilde{g}^{\m\n}=-\frac{d-2}{2}\tilde{R}$. Comparing this to \eqref{eomphysical}, we see that the trace of $\tilde{T}_\m^\m$ satisfies
 
\be\label{tracerel1}
\tilde{T}_{\mu}^\mu=-d\lambda X e^{d\Phi}.
\ee
Together with \eqref{Tisotropic}, this gives \cite{Caputa:2019pam}
\be\label{omegaequ1}
\begin{aligned}
  \hspace{-3mm} d\omega_d=d\lambda e^{-d\Phi}\Bigg(\frac{d}{d-1}\omega_d^2+\frac{2\alpha_d}{\lambda^{\frac{d-2}{d}}e^{-(d-2)\Phi}}\frac{1}{d-1}C_{\m\n}\tilde{g}^{\m\n} \omega_d
   -\frac{1}{d\lambda e^{-d\Phi}}\frac{\alpha_d}{\lambda^{\frac{d-2}{d}}e^{-(d-2)\Phi}}f_d(\tilde{R})\Bigg), 
\end{aligned}
\ee
when writing the $X$ operator explicitly, with 
\be\label{fd1}
\begin{aligned}
\hspace{-3mm}f_d(\tilde{R})=\frac{d-2}{2}\tilde{R}+C_{\mu\n} \tilde{g}^{\m\n}+d\lambda e^{-d\Phi} \frac{\alpha_d}{\lambda^{\frac{d-2}{d}}e^{-(d-2)\Phi}}\left(C_{\mu\nu}C_{\rho\sigma}\tilde{g}^{\m\rho}\tilde{g}^{\nu\sigma}-\frac{1}{d-1}(C_{\mu\nu}\tilde{g}^{\m\n})^2\right).
\end{aligned}
\ee
We can solve \eqref{omegaequ1} to find
\be\label{omega1}
\begin{aligned}
    \omega_d=\frac{d-1}{2d\lambda e^{-d\Phi}}\Bigg(&1-\frac{2\alpha_d\lambda^{\frac{2}{d}}e^{-2\Phi}}{d-1}C_{\m\n}\tilde{g}^{\m\n}\\
    &- \sqrt{\left(1-\frac{2\alpha_d\lambda^{\frac{2}{d}}e^{-2\Phi}}{d-1}C_{\m\n}\tilde{g}^{\m\n}\right)^2+\frac{4\alpha_d\lambda^{\frac{2}{d}}e^{-2\Phi}}{d-1}f_d(\tilde{R})}\Bigg).
\end{aligned}
\ee
We chose the negative branch of the square root to match the $\l \rightarrow 0$ limit (in particular, so that the only divergences that appear in this limit are logarithmic ones in even dimensions). Using the explicit form of $C_{\m\n}$ in terms of the curvature counterterms \eqref{cexp}, on the sphere we have
\be\label{cisotropic1}
C_{\mu\nu}=\frac{C_{\rho\sigma}\tilde{g}^{\rho\sigma}}{d}\tilde{g}_{\mu\nu}.
\ee
Plugging \eqref{cisotropic1} into \eqref{fd1} we find
\be
f_d(\tilde{R})=\frac{d-2}{2}\tilde{R}+C_{\mu\n}\tilde{g}^{\m\n}-\frac{\lambda^{\frac{2}{d}}e^{-2\Phi}\alpha_d(C_{\m\n}\tilde{g}^{\m\n})^2}{d-1}.
\ee
Using this we can simplify \eqref{omega1}:
\be\label{omegaiso1}
\omega_d=\frac{d-1}{2d\lambda e^{-d\Phi}}\left(1-\frac{2\alpha_d\lambda^{\frac{2}{d}}e^{-2\Phi}}{d-1}C_{\mu\n}\tilde{g}^{\m\n}-\sqrt{1+\frac{2(d-2)\alpha_d\lambda^{\frac{2}{d}}e^{-2\Phi}}{d-1}\tilde{R}}\right).
\ee
Consequently, using \eqref{cisotropic1} and \eqref{omegaiso1} we can write
\be
\begin{aligned}
\tilde{t}_{\mu\nu}&=\tilde{T}_{\mu\nu}+\f{\alpha_d}{\lambda^{\f{d-2}{d}}e^{-(d-2)\Phi}}C_{\mu\nu}=\omega_d \tilde{g}_{\mu\nu}+\frac{\alpha_d}{d\lambda^{\frac{d-2}{d}}e^{-(d-2)\Phi}}C_{\rho\sigma}\tilde{g}^{\rho\sigma}\tilde{g}_{\mu\nu}\\
&=\f{d-1}{2d\lambda e^{-d\Phi}}\left(1-\sqrt{1+\frac{2(d-2)\alpha_d\lambda^{\frac{2}{d}}e^{-2\Phi}\tilde{R}}{d-1}}\right)\tilde{g}_{\mu\nu}.
\end{aligned}
\ee
Thus
\be
\begin{aligned}
	\tilde{t}_{\mu\nu}\tilde{t}^{\mu\nu}-\frac{1}{d-1}(\tilde{t}_\mu^\mu)^2=&\left(\tilde{T}_{\mu\nu}+\f{\alpha_d}{\lambda^{\f{d-2}{d}}e^{-(d-2)\Phi}}C_{\mu\nu}\right)\left(\tilde{T}_{\rho\sigma}+\f{\alpha_d}{\lambda^{\f{d-2}{d}}e^{-(d-2)\Phi}}C_{\rho\sigma}\right)\tilde{g}^{\m\rho}\tilde{g}^{\nu\sigma}\\
    &-\frac{1}{d-1}\left(\tilde{T}_{\mu}^\mu+\f{\alpha_d}{\lambda^{\f{d-2}{d}}e^{-(d-2)\Phi}}C_{\mu\n}\tilde{g}^{\m\n}\right)^2\\
	&=-\frac{d-1}{4d\lambda^2 e^{-2d\Phi}}\left(1-\sqrt{1+\frac{2(d-2)\alpha_d\lambda^{\frac{2}{d}}e^{-2\Phi}\tilde{R}}{d-1}}\right)^2.
\end{aligned}
\ee
Now we can finally write the deformation term in the boundary action \eqref{bndryinitial2} on the sphere using the explicit form of the $X$ operator \eqref{xoperator}: 
\begin{equation}
	\begin{aligned}
	\int d^dx&\sqrt{\tilde{g}}\int_0^\lambda d\bar{\l}Xe^{d\Phi}\\
	=&I_{t\overline{t}}[\lambda]+\int d^dx\sqrt{\tilde{g}}\int_0^\lambda d\bar{\l}\frac{1}{d\,\bar{\l}}\frac{\alpha_d}{\bar{\l}^{\frac{d-2}{d}}e^{-(d-2)\Phi}}\left(\frac{d-2}{2}\tilde{R}+C_{\mu\nu}(\bar{\l})\tilde{g}^{\mu\nu}\right),
	\end{aligned}
\end{equation}
where
\be\label{defaction1}
\begin{aligned}
I_{t\overline{t}}[\lambda]&\equiv\int d^d x \sqrt{\tilde g} \int_0^\lambda d \bar{\l} \, \left(\tilde t_{\m\n} \tilde t^{\m\n} - \f{1}{d-1}(\tilde t^\m_\m)^2\right)e^{-d\Phi}\\
	&=-\int d^dx\sqrt{\tilde{g}}\int_{0}^\lambda d\bar{\l} \frac{d-1}{4d\bar{\l}^2 e^{-d\Phi}}\left(1-\sqrt{1+\frac{2(d-2)\alpha_d\bar{\l}^{\frac{2}{d}}e^{-2\Phi}\tilde{R}}{d-1}}\right)^2.
\end{aligned}
\ee
This can be evaluated to give 
\begin{equation}\label{ittintegrated}
		\begin{aligned}
			&I_{t\overline{t}}
			=\mathcal{F}(\bar{\l})\big|^{\bar{\l}=\lambda}_{\bar{\l}=0},
		\end{aligned}
\end{equation}
with 
    \begin{equation}
\begin{aligned}\label{curlyf}
   &\mathcal{F}(\lambda)\equiv\f{\vol[S^d]}{4\lambda e^{-d\Phi}}\Bigg[2-\f{2}{d}+2\alpha_d\lambda^{\f{2}{d}}e^{-2\Phi}\tilde{R} -2\sqrt{1+\f{2(d-2)\alpha_d\lambda^{\f{2}{d}}e^{-2\Phi}\tilde{R}}{d-1}}\\
            &+\frac{i^{d-1}\sqrt{\pi}\Gamma[\f{d+1}{2}]}{\Gamma[1+\f{d}{2}]}\left(\f{2(d-2)\alpha_d\lambda^{\f{2}{d}}e^{-2\Phi}\tilde{R}}{d-1}\right)^{\frac{d}{2}}\\
            &+\f{\sqrt{2}}{d+1}\sqrt{\f{(d-1)}{(d-2)\alpha_d\lambda^{\f{2}{d}}e^{-2\Phi}\tilde{R}}}{}_2F_1\left(\f{1}{2},\f{d+1}{2};\frac{d+3}{2};-\f{(d-1)}{2(d-2)\alpha_d\lambda^{\f{2}{d}}e^{-2\Phi}\tilde{R}}\right)\Bigg].
\end{aligned}
\end{equation}

\noindent For constant $\Phi$ on the sphere, we can rewrite $C_{\mu\nu}$ given in \eqref{cexp} in terms of fiducial parameters
\begin{equation}
	\begin{aligned}
\hspace{-4mm}		C_{\mu\nu}(\lambda)=\Bigg(&-\frac{(d-2)}{2d}\tilde{R}+\frac{(d-2)^2}{4d(d-1)}\alpha_d\lambda^{\frac{2}{d}}e^{-2\Phi}\tilde{R}^2-\frac{(d-2)^3}{4d(d-1)^2}\alpha_d^2\lambda^{\frac{4}{d}}e^{-4\Phi}\tilde{R}^3+\dots\Bigg)\tilde{g}_{\mu\nu}.
	\end{aligned}
\end{equation}
Note that in even dimension $d$, the term proportional to $\tilde{R}^{\f{d}{2}}$ is not included in the expansion due to the $n \neq d/2$ constraint on the counterterm sum in the action \eqref{bndryinitial2}. Taking the trace gives
\begin{equation}\label{ctrace}
	\begin{aligned}
C_{\mu\nu}(\lambda)\tilde{g}^{\mu\nu}=&-\frac{(d-2)}{2}\tilde{R}+\frac{(d-2)^2}{4(d-1)}\alpha_d\lambda^{\frac{2}{d}}e^{-2\Phi}\tilde{R}^2-\frac{(d-2)^3}{4(d-1)^2}\alpha_d^2\lambda^{\frac{4}{d}}e^{-4\Phi}\tilde{R}^3+\dots\:.
	\end{aligned}
\end{equation}
The form of the full series lets us write
\begin{equation}\label{cint}
	\begin{aligned}
		&\int d^dx\sqrt{\tilde{g}}\int_0^\lambda d\bar{\l}\frac{1}{d\bar{\l}}\frac{\alpha_d}{\bar{\l}^{\frac{d-2}{d}}e^{-(d-2)\Phi}}\left(\frac{d-2}{2}\tilde{R}+C_{\mu\nu}(\bar{\l})\tilde{g}^{\mu\nu}\right)=\\
        &\frac{(d-1)\vol[S^d]}{6 e^{-d\Phi}}\sum_{n=2,n\neq \frac{d}{2}}^\infty(-1)^{n+1}\frac{3}{4^nn}\binom{2n-2}{n-1}\frac{\bar{\l}^{-1+\frac{2n}{d}}}{\frac{d}{2}-n}\left(\frac{2(d-2)}{d-1}\alpha_d e^{-2\Phi}\tilde{R}\right)^n \Bigg|_{\bar{\l}=0}^{\bar{\l}=\lambda}.
	\end{aligned}
\end{equation}
\noindent The last ingredient in the action is the counterterm sum, which on a spherical background $ds^2=e^{2\Phi}d\Omega_{d}^2$ can be written as
\begin{equation}\label{ict}
	\begin{aligned}
		\sum_{n=2,n\neq \frac{d}{2}}^{\infty}&I_{ct}^{(n)}=-\frac{1}{64\pi Gd(d-1)(d-4)}\int d^dx\sqrt{\tilde{g}}e^{(d-4)\Phi}\tilde{R}^2\\
        &+\frac{1}{128\pi Gd^2(d-1)^2(d-6)}\int d^dx\sqrt{\tilde{g}}e^{(d-6)\Phi}\tilde{R}^3+\dots \\
		=&\frac{(d-1)\vol[S^d]}{6 e^{-d\Phi}}\sum_{n=2,n\neq \frac{d}{2}}^\infty(-1)^{n+1}\frac{3}{4^nn}\binom{2n-2}{n-1}\frac{\lambda^{-1+\frac{2n}{d}}}{\frac{d}{2}-n}\left(\frac{2(d-2)}{d-1}\alpha_d e^{-2\Phi}\tilde{R}\right)^n ,
	\end{aligned}
\end{equation}
where we used the dictionary \eqref{params} to translate to the boundary parameters and $d\tilde{s}^2=d\Omega^2_{d}$. We see that \eqref{cint} and \eqref{ict} imply  
\begin{equation}\label{ctpluscint}
\begin{aligned}
    &-\sum_{n=2,n\neq \frac{d}{2}}^{\infty}I_{ct}^{(n)}+ \int d^dx\sqrt{\tilde{g}}\int_0^\lambda d\bar{\l}\frac{1}{d\bar{\l}}\frac{\alpha_d}{\bar{\l}^{\frac{d-2}{d}}e^{-(d-2)\Phi}}\left(\frac{d-2}{2}\tilde{R}+C_{\mu\nu}(\bar{\l})\tilde{g}^{\mu\nu}\right)\\
    &=-\frac{(d-1)\vol[S^d]}{6 e^{-d\Phi}}\sum_{n=2,n\neq \frac{d}{2}}^\infty(-1)^{n+1}\frac{3}{4^nn}\binom{2n-2}{n-1}\frac{1}{\frac{d}{2}-n}\left(\frac{2(d-2)}{d-1}\alpha_d e^{-2\Phi}\tilde{R}\right)^n \lim_{\epsilon\rightarrow 0}\epsilon^{-1+\frac{2n}{d}},
\end{aligned}
\end{equation}
namely, the upper limit of \eqref{cint} gets cancelled against the counterterm sum in the original action \eqref{bndryinitial2}. Note that the   $\bar{\l}\rightarrow 0$ limit of the integral is encapsulated by a cutoff $\bar{\l}=\epsilon$ as $\epsilon\rightarrow 0$. We will choose the same scheme for all the other $\bar{\l}\rightarrow 0$ limits that we will see in this section. At this point we momentarily separate the analysis of even and odd dimensions because of the qualitative differences between the Wess-Zumino, matter, and deformation terms in the action. However, we shall see that the final result for the on-shell action will be the same for both cases.

A careful analysis of the lower limit of \eqref{ittintegrated} in odd dimensions (see  appendix \ref{odddlab}) gives
\begin{equation}\label{ittintegrated1}
	\begin{aligned}
&I_{t\overline{t}}[\lambda]=\mathcal{F}(\lambda)\\
		&+\frac{(d-1)\vol[S^d]}{6 e^{-d\Phi}}\sum_{n=2}^\infty(-1)^{n+1}\frac{3}{4^nn}\binom{2n-2}{n-1}\frac{1}{\frac{d}{2}-n}\left(\frac{2(d-2)}{d-1}\alpha_d e^{-2\Phi}\tilde{R}\right)^n\lim_{\epsilon\rightarrow 0}\epsilon^{-1+\frac{2n}{d}}.
	\end{aligned}
\end{equation}
This together with \eqref{ctpluscint} implies that in the boundary action \eqref{bndryinitial2} we have the following simplification:
\begin{equation}
\begin{aligned}\label{oddixplusict}
   -\sum_{n=2}^{\infty}I_{ct}^{(n)}&+ \int d^d x \sqrt{\tilde{g}} \int_0^\lambda d \bar{\l} \, Xe^{d\Phi}=\mathcal{F}(\lambda).
\end{aligned}
\end{equation}
Furthermore, in odd dimensions we have no anomaly and the matter action as shown in Appendix \ref{odddlab} is given by 
\begin{equation}\label{imodddim}
    I_m=\frac{d\Gamma\left[-\frac{d}{2}\right]\Gamma\left[\frac{d+1}{2}\right]}{16\pi^{\frac{3}{2}}G}\vol[S^d].
\end{equation}
Plugging this together with \eqref{oddixplusict} into the boundary action \eqref{bndryinitial2}, using the $\Phi$ saddle \eqref{phistar}, and translating the parameters using the dictionary \eqref{params} and \eqref{mudef}, leads to the following expression for the boundary on-shell action in odd dimensions
\begin{equation}\label{on-shellodd}
\begin{aligned}
    \log Z_{\text{bdy}}=-I=&\f{2\pi^{\f{d+1}{2}}}{8\pi G\Gamma[\f{d+1}{2}]}\left(\f{d}{\sqrt{K^2-d^2}}\right)^d \left(\f K d - \f{d^3 \,{}_2 F_1\left(\f 1 2, \f{d+1}{2}; \f{d+3}{2}; \f{d^2}{d^2-K^2}\right)}{d(d+1) \sqrt{K^2-d^2}}\right).
\end{aligned}
\end{equation}

For the even dimensional case the lower limit of \eqref{ittintegrated} is studied in appendix \ref{evendlab}, which allows us to write
\begin{equation}
    \begin{aligned}
&I_{t\overline{t}}[\lambda]
		=\mathcal{F}(\lambda) -	\frac{\vol[S^d]}{2}\binom{d}{\frac{d}{2}}\left(-\frac{(d-2)\alpha_d\tilde{R}}{2(d-1)}\right)^{\frac{d}{2}}\Bigg[\frac{1}{d-1}+\Phi-\frac{1}{d}\lim_{\epsilon\rightarrow 0}\log\epsilon\\&-(H_{d}-H_{\frac{d}{2}})-\frac{1}{2}\log\left(-\frac{(d-2)\alpha_d\tilde{R}}{2(d-1)}\right)\Bigg]\\
		&+\frac{(d-1)\vol[S^d]}{6 e^{-d\Phi}}\sum_{n=2,n\neq \frac{d}{2}}^\infty(-1)^{n+1}\frac{3}{4^nn}\binom{2n-2}{n-1}\frac{1}{\frac{d}{2}-n}\left(\frac{2(d-2)}{d-1}\alpha_d e^{-2\Phi}\tilde{R}\right)^n\lim_{\epsilon\rightarrow0} \epsilon^{-1+\frac{2n}{d}},
	\end{aligned}
\end{equation}
where $H_d$ and $H_{\f{d}{2}}$ are harmonic numbers. This together with \eqref{ctpluscint} implies
    \begin{align}
         &-\sum_{n=2,n\neq \frac{d}{2}}^{\infty}I_{ct}^{(n)}+ \int d^d x \sqrt{\tilde{g}} \int_0^\lambda d \bar{\l} \, Xe^{d\Phi}\nonumber\\&=\mathcal{F}(\lambda)-	\frac{\vol[S^d]}{2}\binom{d}{\frac{d}{2}}\left(-\frac{(d-2)\alpha_d\tilde{R}}{2(d-1)}\right)^{\frac{d}{2}}\Bigg[\frac{1}{d-1}+\Phi-\frac{1}{d}\lim_{\epsilon\rightarrow 0}\log\epsilon-(H_{d}-H_{\frac{d}{2}})\nonumber\\&-\frac{1}{2}\log\left(-\frac{(d-2)\alpha_d\tilde{R}}{2(d-1)}\right)\Bigg].\label{evenctplusx}
    \end{align}
In even dimensions, the Wess-Zumino and the matter actions are derived in appendix \ref{evendlab}:
\begin{equation}
\begin{aligned}
    I_{WZ}&=\frac{(-1)^{\frac{d}{2}}\pi^{\frac{d}{2}} }{2\pi G\Gamma\left[\frac{d}{2}\right]}\Phi,\\
    I_m&=\frac{\vol[S^d]}{2}\binom{d}{\frac{d}{2}}\left(-\frac{(d-2)\alpha_d\tilde{R}}{2(d-1)}\right)^{\frac{d}{2}}\Bigg[\frac{1}{d-1}-\frac{1}{d}\lim_{\epsilon\rightarrow 0}\log\epsilon-(H_{d}-H_{\frac{d}{2}})\\
	&-\frac{1}{2}\log\left(-\frac{(d-2)\alpha_d\tilde{R}}{2(d-1)}\right)+\frac{i\pi}{2}\Bigg].
\end{aligned}
\end{equation}
These, combined with \eqref{evenctplusx}, the $\Phi$ saddle \eqref{phistar}, and the dictionary \eqref{params} and \eqref{mudef}, are plugged into  the boundary action \eqref{bndryinitial2} to give
\begin{equation}\label{on-shelleven}
\begin{aligned}
   \log Z_{\text{bdy}}= -I=& \f{2\pi^{\f{d+1}{2}}}{8\pi G\Gamma[\f{d+1}{2}]}\left(\f{d}{\sqrt{K^2-d^2}}\right)^d \left(\f K d - \f{d^3 \,{}_2 F_1\left(\f 1 2, \f{d+1}{2}; \f{d+3}{2}; \f{d^2}{d^2-K^2}\right)}{d(d+1) \sqrt{K^2-d^2}}\right).
\end{aligned}
\end{equation}
We see that in both the odd and even cases, the boundary expressions match the bulk sphere partition function \eqref{logZgen}.

\section{Conclusions}
A natural question arises when trying to generalize the duality of \cite{Allameh:2025gsa}, which heavily uses the conformal anomaly and  Liouville theory,  to $d>2$. What is to take the place of Liouville theory in odd dimensions, where there is no conformal anomaly? The answer turned out to be quite interesting. The universal piece that exists in all $d>2$ is an Einstein-Hilbert term $R$, which supplied the dynamics of the Weyl mode when moved to the fiducial metric. This dynamics is a two-derivative term with an overall minus sign, reflecting the conformal mode problem, just as in 2d. In even dimensions, we also found higher-derivative terms coming from the anomaly effective action, which combined with the cosmological constant term to form a higher-dimensional version of Liouville theory \cite{Levy:2018bdc}. The conformal anomaly vanishes for all dimensions: in odd dimensions the matter theory has no anomaly, whereas in even dimensions the anomaly of the matter theory is canceled by the anomaly of the higher-dimensional Liouville theory. Our final theory is given by \eqref{actiond}, which we showed reproduces the radial Hamiltonian constraint in the bulk, in addition to several on-shell actions. It would be interesting to use this theory to reproduce some of the thermodynamics uncovered in \cite{Banihashemi:2025qqi}.

Some additional checks would be worthwhile. Loops in the bulk would be an interesting calculation to tackle, although comparing against the boundary would require defining the theory beyond large $N$, which is difficult even in $d=2$. A classical check one can do is that of correlation functions. In the case of AdS$_3$, the stress tensor correlators were calculated and matched between bulk and boundary, although this is not very impressive since all stress tensor correlators vanished due to $c=0$. For $d>2$, the stress tensor correlators should not vanish. In some special cases, like even $d>2$, the vanishing anomalies indicate that the stress tensor two-point function should vanish. A bulk calculation on a fixed sphere saddle would give a nonzero answer, although we expect that a vanishing answer is obtained by properly integrating over the family of sphere saddles related by isometries of AdS that do not keep the sphere fixed. In other words, the expectation value acquired by $e^{\Phi}$ means that the SO$(d+1,1)$ symmetry is spontaneously broken to SO$(d+1)$, and this must be dealt with appropriately.

\section*{Acknowledgments}
The authors would like to thank Dionysios Anninos for many illuminating conversations about these topics. We would also like to thank Batoul Banihashemi, Beatrix M\"uhlmann, Rob Myers, Stephen Shenker, and Themistocles Zikopoulos for conversations. The authors are supported by DOE grant DE-SC001010. The authors also acknowledge the use of AI tools, ChatGPT and Claude, for the calculations in Appendix A and C, and for final proofreading. 

\appendix

\section{Weyl mode equation of motion}\label{eomwithanomaly}
In this appendix we present a careful derivation of the equation of motion \eqref{eomfirst} for the Weyl mode $\Phi$ in the boundary theory:
\be\label{eomfirstappendix}
\f{e^{(d-2)\Phi}}{16\pi G}  \left( -\tilde{R} + 2(d-1) \tilde\Box \Phi + (d-2)(d-1) (\tilde\nabla \Phi)^2\right)+d \m e^{d\Phi} - d \l\, \tilde t\tilde{\bar{t}} e^{-d\Phi} = 0\,.
\ee
The boundary theory action \eqref{actiond} is given by
\begin{equation}
	\begin{aligned}
		I=I_m[\tilde{g}]&+I_{WZ}[\Phi,\tilde{g}] -\f{1}{16\pi(d-2) G}\int d^d x \sqrt{\tilde g} \left(\tilde R+(d-1)(d-2)(\tilde\nabla \Phi)^2\right)e^{(d-2)\Phi} \\&+ \int d^d x \sqrt{\tilde g} \m e^{d\Phi} + \int d^d x \sqrt{\tilde g} \int^\l d \bar\l \, \left(\tilde t_{\m\n} \tilde t^{\m\n} - \f{1}{d-1}(\tilde t^\m_\m)^2\right)e^{-d\Phi}.\label{actiondanomaly}
	\end{aligned}
\end{equation}
 Every term except the last one in \eqref{eomfirstappendix} is derived from a straightforward variation of the Ricci term, the $(\tilde \nabla \Phi)^2$ term, and the cosmological constant term in \eqref{actiondanomaly}. The last term in the equation of motion \eqref{eomfirstappendix} comes from varying 
\begin{equation}\label{wzandttbar}
	I_{WZ}[\Phi,\tilde{g}], \quad I_{t\overline{t}}\equiv \int d^d x \sqrt{\tilde g} \int^\l d \bar\l \, \left(\tilde t_{\m\n} \tilde t^{\m\n} - \f{1}{d-1}(\tilde t^\m_\m)^2\right)e^{-d\Phi}.
\end{equation}

Let $W[g]$ be the effective action of the holographic CFT on the metric $g_{\m\n} = e^{2\Phi}\tilde{g}_{\m\n}$. The matter action and the Wess--Zumino action are
\be\label{Wdef1}
I_m[\tilde g]\equiv W[\tilde g],\qquad I_{WZ}[\Phi,\tilde g]\equiv W[e^{2\Phi}\tilde g]-W[\tilde g],
\ee
so that $I_m[\tilde{g}]+I_{WZ}[\Phi,\tilde{g}]=W[g]$, and,
\be\label{wzvariation1}
\frac{\delta I_{WZ}}{\delta\Phi(x)}=\sqrt g\,\mathcal A(x),
\ee
where $\mathcal{A}$ is the anomaly. Moreover we have:
\be\label{W21}
\frac{\delta}{\delta\Phi(x)}\int d^dy\sqrt g\,\mathcal A(y)=0,
\ee
due to the Weyl invariance of the integrated anomaly. 

Our claim is that
\be\label{claim1}
\frac{\delta}{\delta\Phi(x)}\bigl(I_{WZ}+I_{t\overline{t}}[\lambda]\bigr)=-d\lambda\,\sqrt{\tilde{g}}\left(\tilde{t}_{\m\n}\tilde{t}^{\m\n}-\frac{1}{d-1}(\tilde{t}_\m^\m)^2\right)e^{-d\Phi}.
\ee
Define 
\begin{equation}\label{curlyb}
	\mathcal{B}_{\lambda}(x)\equiv\frac{\delta}{\delta\Phi(x)}\left(I_{WZ}+I_{t\overline{t}}[\lambda]\right)+d\lambda\sqrt{\tilde{g}}\left(\tilde{t}_{\m\n}\tilde{t}^{\m\n}-\frac{1}{d-1}(\tilde{t}_\m^\m)^2\right)e^{-d\Phi}.
\end{equation}
Then to prove the claim \eqref{claim1} it suffices to show  $\mathcal{B}_{\lambda}=0$. We will prove this, first for $d=3,4$ and then generalize it to $d>4$. Note that our argument below will include anomaly contributions; for odd dimensions the same line of logic follows with the anomaly $\mathcal{A}$, the Wess-Zumino action $I_{WZ}$ and its contribution to the stress tensor not being present. See \cite{Allameh:2025gsa} for the case of $d=2$. Let us outline the logic for proving $\mathcal{B}_\lambda=0$ in three steps. First, we will show that the quantity $\mathcal{B}_{\lambda}$ satisfies a first-order differential equation. Secondly, we will argue that $\lim_{\lambda\rightarrow 0}\mathcal{B}_\lambda=0$. Finally, we will argue that $\mathcal{B}_{\lambda}=0$  is the only solution to the differential equation with the boundary condition $\lim_{\lambda\rightarrow 0}\mathcal{B}_\lambda=0$.

 Before proceeding further we discuss some of the properties of $\tilde{t}_{\m\n}$ that will be useful in our argument to prove \eqref{claim1}. We can write an action that has $\tilde{t}_{\m\n}$ as its stress tensor:
\begin{equation}\label{icurly}
	\mathcal{I}_{\lambda}\equiv I_m[\tilde{g}]+I_{WZ}[\Phi,\tilde{g}]+I_{t\overline{t}}[\lambda]-\frac{\alpha_d}{2\lambda^{\frac{d-2}{d}}}\int d^dx \sqrt{g}R\quad \implies \quad \tilde{t}_{\m\n}=-\frac{2}{\sqrt{\tilde{g}}}\frac{\delta \mathcal{I}_{\lambda}}{\delta\tilde{g}^{\m\n}}.
\end{equation}
This action is the same as \eqref{actiondanomaly}, except it is missing the cosmological constant term.  Looking back at \eqref{icurly}, since $I_m[\tilde{g}]+I_{WZ}[\Phi,\tilde{g}]=W[g]$, and the Ricci term is a functional of the physical metric $g_{\m\n}$, $I_{t\overline{t}}$ is constructed purely from a seed action that depends on $g_{\m\n}$. Thus $\mathcal{I}_{\lambda}$ also only depends on $g_{\m\n}$, i.e. it depends on $\tilde{g}_{\m\n}$ and $\Phi$ only through $g_{\m\n}=e^{2\Phi}\tilde{g}_{\m\n}$. Consequently, a change $\Phi\rightarrow\Phi+\sigma$, $\tilde{g}_{\m\n}\rightarrow e^{-2\sigma}\tilde{g}_{\m\n}$ leaves $g_{\m\n}$, and hence $\mathcal{I}_{\lambda}$ invariant. Thus we can write 
\begin{equation}\label{tracecurlyI}
	\int d^dx\, \sigma \left(\frac{\delta\mathcal{I}_{\lambda}}{\delta\Phi}+2\tilde{g}^{\mu\nu}\frac{\delta\mathcal{I}_{\lambda}}{\delta\tilde{g}^{\m\n}}\right)=0\implies \frac{\delta\mathcal{I}_{\lambda}}{\delta \Phi(x)}=\sqrt{\tilde{g}}\,\tilde{t}_\m^\m(x).
\end{equation}
Consider a diffeomorphism generated by a vector field $\xi^\m$, $\delta\tilde{g}^{\m\n}=-(\tilde{\nabla}^\m\xi^\n+\tilde{\nabla}^\n\xi^\m)$ and $\delta\Phi=\xi^\m\partial_\m\Phi$. Invariance of the action $\mathcal{I}_{\lambda}$  under such a diffeomorphism and \eqref{tracecurlyI} then imply
\begin{equation}\label{conservation}
	\int d^dx\left(-\frac{1}{2}\sqrt{\tilde{g}}\tilde{t}_{\m\n}\right)\left(-2\tilde{\nabla}^\m\xi^\n\right)+\int d^dx\sqrt{\tilde{g}}\,\tilde{t}_\rho^\rho\xi^\n\partial_\n\Phi=0\implies\tilde{\nabla}^\m \tilde{t}_{\m\n}-\tilde{\nabla}_\nu\Phi\,\tilde{t}^\m_\m=0,
\end{equation}
which is the conservation $\nabla^\m t_{\m\n}=0$ written in terms of the fiducial metric. 

\subsection{$d=3,4$ case}
Let us focus on $d=3,4$ case first. We will keep $d$ explicit to be able to use the formulas for higher dimensions later. The only qualitative difference  in the argument below between $d=3$ and $d=4$ is the anomaly. We have the following flow equation
\begin{equation}\label{flowd4}
	\frac{\partial}{\partial\lambda}I_{t\overline{t}}=\int d^dx\sqrt{\tilde{g}}\left(\tilde{t}_{\m\n}\tilde{t}^{\m\n}-\frac{1}{d-1}(\tilde{t}_\m^\m)^2\right)e^{-d\Phi}.
\end{equation}
Let us calculate $\partial_{\lambda}\mathcal{B}_{\lambda}$. Looking at the definition of $\mathcal{B}_{\lambda}$ in  \eqref{curlyb}, since $I_{WZ}$ does not depend on $\lambda$, we have 
\begin{equation}\label{bcurlyderivative}
\begin{aligned}
	\frac{\partial \mathcal{B}_{\lambda}(x)}{\partial\lambda}=&d\lambda\sqrt{\tilde{g}}e^{-d\Phi(x)}\frac{\partial}{\partial\lambda}\left(\tilde{t}_{\m\n}\tilde{t}^{\m\n}-\frac{1}{d-1}(\tilde{t}_\m^\m)^2\right)(x)\\
    &+\int d^dy \sqrt{\tilde{g}}e^{-d\Phi(y)}\frac{\delta}{\delta\Phi(x)}\left[\left(\tilde{t}_{\m\n}\tilde{t}^{\m\n}-\frac{1}{d-1}(\tilde{t}_\m^\m)^2\right)(y)\right].
\end{aligned}
\end{equation}
To simplify the first term, we use the fact that $\tilde{t}_{\m\n}$ is the stress tensor of $\mathcal{I}_{\lambda}$, \eqref{icurly}, to obtain
\begin{equation}\begin{aligned}
    \frac{\partial}{\partial\lambda}\tilde{t}_{\m\n}(x)=&-\frac{2}{\sqrt{\tilde{g}}}\frac{\delta}{\delta\tilde{g}^{\m\n}(x)}\int d^dy\sqrt{\tilde{g}}\left(\tilde{t}_{\m\n}\tilde{t}^{\m\n}-\frac{1}{d-1}(\tilde{t}_\m^\m)^2\right)e^{-d\Phi}(y)\\&-\frac{(d-2)\alpha_d}{d\lambda^{\frac{2d-2}{d}}}e^{(d-2)\Phi}G_{\m\n}(x).
\end{aligned}
\end{equation} 
This then implies 
\begin{equation}\label{rhscurlybderfirst}
	\begin{aligned}
	d&\lambda\sqrt{\tilde{g}}e^{-d\Phi}\frac{\partial}{\partial\lambda}\left(\left(\tilde{t}_{\m\n}\tilde{t}^{\m\n}-\frac{1}{d-1}(\tilde{t}_\m^\m)^2\right)(x)\right)=\\
	&-4d\lambda e^{-d\Phi}\left(\tilde{t}^{\m\n}-\frac{1}{d-1}\tilde{g}^{\m\n}\tilde{t}^\rho_\rho\right)(x)\frac{\delta}{\delta\tilde{g}^{\m\n}(x)}\int d^dy\sqrt{\tilde{g}}\left(\tilde{t}_{\sigma\alpha}\tilde{t}^{\sigma\alpha}-\frac{1}{d-1}(\tilde{t}_\sigma^\sigma)^2\right)e^{-d\Phi}(y)\\
	&-\frac{2(d-2)\alpha_d}{\lambda^{\frac{d-2}{d}}}\sqrt{\tilde{g}}e^{-2\Phi}G_{\m\n}\left(\tilde{t}^{\m\n}-\frac{1}{d-1}\tilde{g}^{\m\n}\tilde{t}^{\rho}_\rho\right)(x),
	\end{aligned}
\end{equation}
For the second term, we again use the fact that $\tilde{t}_{\m\n}$ is the stress tensor of $\mathcal{I}_{\lambda}$ along with the definition of $\mathcal{B}_{\lambda}$ in \eqref{curlyb}. We get
\begin{equation}\label{rhscurlybdersecond}
	\begin{aligned}
		&\int d^dy\sqrt{\tilde{g}}e^{-d\Phi(y)}\frac{\delta}{\delta\Phi(x)}\left[\left(\tilde{t}_{\m\n}\tilde{t}^{\m\n}-\frac{1}{d-1}(\tilde{t}_\m^\m)^2\right)(y)\right]\\
        &=-4\int d^dy e^{-d\Phi}\left(\tilde{t}^{\m\n}-\frac{1}{d-1}\tilde{g}^{\mu\nu}\tilde{t}^{\rho}_\rho\right)(y)\frac{\delta}{\delta\tilde{g}^{\mu\nu}(y)}\frac{\delta\mathcal{I}_{\lambda}}{\delta\Phi(x)}\\
		&=-4\int d^dy e^{-d\Phi}\left(\tilde{t}^{\m\n}-\frac{1}{d-1}\tilde{g}^{\m\n}\tilde{t}^\rho_\rho\right)(y) \frac{\delta}{\delta \tilde{g}^{\m\n}(y)}\left[\mathcal{B}_{\lambda}(x)-d\lambda\sqrt{\tilde{g}}\left(\tilde{t}_{\sigma\alpha}\tilde{t}^{\sigma\alpha}-\frac{1}{d-1}(\tilde{t}_\sigma^\sigma)^2\right)e^{-d\Phi}(x)\right]\\
		&\qquad+\frac{2(d-2)\alpha_d}{\lambda^{\frac{d-2}{d}}}\sqrt{\tilde{g}}e^{-2\Phi}G_{\m\n}\left(\tilde{t}^{\m\n}-\frac{1}{d-1}\tilde{g}^{\m\n}\tilde{t}^\rho_\rho\right)(x).
	\end{aligned}
\end{equation}
where in obtaining the second equality from the first, we also used the conservation condition \eqref{conservation}. Combining the results in \eqref{rhscurlybderfirst} and \eqref{rhscurlybdersecond}, we can simplify \eqref{bcurlyderivative} to get
\begin{equation}
    \begin{aligned}
        \partial_\lambda\mathcal{B}_\lambda=&-4\int d^dy e^{-d\Phi}\left(\tilde{t}^{\mu\nu}-\frac{1}{d-1}\tilde{g}^{\m\n}\tilde{t}^{\rho}_\rho\right)(y)\frac{\delta\mathcal{B}_\lambda(x)}{\delta\tilde{g}^{\mu\nu}(y)}\\
        &+4d\lambda e^{-d\Phi(x)}\int d^dy e^{-d\Phi(y)}\left(\tilde{t}^{\m\n}-\frac{1}{d-1}\tilde{g}^{\m\n}\tilde{t}^\rho_\rho\right)(y) \frac{\delta}{\delta \tilde{g}^{\m\n}(y)}\left[\sqrt{\tilde{g}}\left(\tilde{t}_{\sigma\alpha}\tilde{t}^{\sigma\alpha}-\frac{1}{d-1}(\tilde{t}_\sigma^\sigma)^2\right)(x)\right]\\
        &-4d\lambda e^{-d\Phi(x)}\int d^dy e^{-d\Phi(y)}\left(\tilde{t}^{\m\n}-\frac{1}{d-1}\tilde{g}^{\m\n}\tilde{t}^\rho_\rho\right)(x) \frac{\delta}{\delta \tilde{g}^{\m\n}(x)}\left[\sqrt{\tilde{g}}\left(\tilde{t}_{\sigma\alpha}\tilde{t}^{\sigma\alpha}-\frac{1}{d-1}(\tilde{t}_\sigma^\sigma)^2\right)(y)\right]
    \end{aligned}
\end{equation}
It can be shown, using the definition $\tilde{t}_{\m\n}=-\f{2}{\sqrt{\tilde{g}}}\f{\delta \mathcal{I}_\lambda}{\delta\tilde{g}^{\m\n}}$ and commutation of variational derivatives with respect to $\tilde{g}_{\m\n}$, that the last two terms cancel with each other. Consequently, we get
\begin{equation}\label{curlybode}
	\frac{\partial \mathcal{B}_{\lambda}(x)}{\partial\lambda}=-4\int d^dy e^{-d\Phi}\left(\tilde{t}^{\m\n}-\frac{1}{d-1}\tilde{g}^{\m\n}\tilde{t}^\rho_\rho\right)(y)\frac{\delta\mathcal{B}_{\lambda}(x)}{\delta \tilde{g}^{\m\n}(y)}.
\end{equation}
This implies that $\mathcal{B}_{\lambda}$ satisfies a linear, homogeneous differential equation in $\lambda$. 

Now, for $d=4$, extract the divergences of $I_{t\overline{t}}$ by writing:
\begin{equation}\label{d4ttbarregulated}
	\begin{aligned}
		I_{t\overline{t}}[\lambda]&=I^{\text{finite}}_{t\overline{t}}[\lambda]-\frac{1}{d}\log \frac{\lambda}{\epsilon}\int d^dx\sqrt{g}\mathcal{A},\\
		 I^{\text{finite}}_{t\overline{t}}[\lambda]&=\int^{\lambda}d\bar{\lambda}\int d^d x\sqrt{\tilde{g}}\left(\tilde{t}_{\m\n}\tilde{t}^{\m\n}-\frac{1}{d-1}(\tilde{t}_\m^\m)^2\right)e^{-d\Phi}+\int^{\lambda}_\epsilon d\bar{\lambda}\int d^d x\sqrt{g}\frac{\mathcal{A}}{d\bar{\lambda}},
	\end{aligned}
\end{equation}
where $\epsilon$ is a cutoff to deal with the logarithm divergence. The action $I^{\text{finite}}_{t\overline{t}}$ goes to zero when $\lambda\rightarrow 0$ due to the behavior of the $X$ operator in this limit (see footnote \ref{footnotexfinite}). Using \eqref{d4ttbarregulated}, we can write $\mathcal{B}_\lambda$ using the Weyl invariance of the integrated anomaly:
\begin{equation}
	\mathcal{B}_{\lambda}(x)=\frac{\delta I^{\text{finite}}_{t\overline{t}}}{\delta\Phi}+d\lambda\left[\sqrt{\tilde{g}}\left(\tilde{t}_{\m\n}\tilde{t}^{\m\n}-\frac{1}{d-1}(\tilde{t}_\m^\m)^2\right)e^{-d\Phi}+\frac{\sqrt{g}\mathcal{A}}{d\lambda}\right].
\end{equation}
So in $d=4$, when $\lambda\rightarrow 0$:
\begin{equation}\label{curlybbc}
 \mathcal{B}_{\lambda}(x)\rightarrow 0.
\end{equation} 
As we mentioned before, for $d=3$ the only difference is the absence of the anomaly. Thus $I^{\text{finite}}_{t\overline{t}}=I_{t\overline{t}}$ for this case and we still get $\mathcal{B}_{\lambda}\rightarrow 0$ as $\lambda\rightarrow 0$. Consequently, for $d=3,4$ the vanishing $\mathcal{B}_{\lambda}$ is a solution of the differential equation \eqref{curlybode} consistent with the boundary condition \eqref{curlybbc}. We now show that this is the only solution. 

To proceed, we can use the fact that the flow \eqref{flowd4} determines $I_{t\overline{t}}$ order by order. This allows us to write 
\begin{equation}\label{expansionlambda}
	I_{t\overline{t}}[\lambda]=\sum_l\sum_{k=0}^{K_l}\mathfrak{c}_{l,k}\lambda^l\left(\log\lambda\right)^k,
\end{equation}
in which $l$ runs over $\frac{1}{d}\mathbb{Z}$ and is bounded below, and each $K_l$ is finite. Coefficients $\mathfrak{c}_{l,k}$ are functionals of $\Phi$ and $\tilde{g}$ that do not depend on $\lambda$. The lowest power in $\tilde{t}_{\m\n}$ is $\lambda^{-\frac{d-2}{d}}$, coming from the term $\frac{\alpha_d}{\lambda^{\frac{d-2}{d}}}e^{(d-2)\Phi}G_{\m\n}$. Consequently, \eqref{flowd4} implies that $I_{t\overline{t}}$ is at least of order $\lambda^{\frac{-d+4}{d}}$.

Now we argue that $\mathcal{B}_{\lambda}=0$ identically. From the definition of $\mathcal{B}_{\lambda}$, \eqref{curlyb}, and the series expansion \eqref{expansionlambda}, it is easy to see that $\mathcal{B}_{\lambda}$ is given by a similar series 
\begin{equation}
    \mathcal{B}_{\lambda}(x)=\sum_{l}\sum_{k=0}^{K_l}\mathfrak{q}_{l,k}(x)\lambda^l\left(\log\lambda\right)^k.
\end{equation}
 Suppose $\mathcal{B}_{\lambda}\neq 0$. Let $l_0$ be the lowest power of $\lambda$ with a nonzero coefficient, and $k_0$ the highest power of $\log\lambda$ at that order, with coefficient $\mathfrak{q}_{l_0,k_0}\neq 0$. Since $\lim_{\lambda\rightarrow 0}\mathcal{B}_{\lambda}= 0$ we must have $l_0>0$. We now proceed by comparing the terms with the lowest power of $\lambda$ on both sides of the flow equation \eqref{curlybode} for $\mathcal{B}_{\lambda}$. Because $\partial_{\lambda}\left(\lambda^l(\log \lambda)^k\right)=\lambda^{l-1}\left(l(\log\lambda)^k+k(\log\lambda)^{k-1}\right)$, the coefficient of $\lambda^{l_0-1}(\log\lambda)^{k_0}$ in $\partial_{\lambda}\mathcal{B}_{\lambda}$ is $l_0\mathfrak{q}_{l_0,k_0}$. On the right-hand side of the differential equation \eqref{curlybode}, $e^{-d\Phi}\left(\tilde{t}^{\m\n}-\frac{1}{d-1}\tilde{g}^{\m\n}\tilde{t}_\rho^\rho\right)$ contains only powers $\lambda^l$ with $l\geq -\frac{d-2}{d}$ due to the lowest powers of $\lambda$ in $\tilde{t}_{\m\n}$ as explained below \eqref{expansionlambda}. So the right-hand side of \eqref{curlybode} contains only powers with $l\geq l_0-\frac{d-2}{d}>l_0-1$. Hence the coefficient of $\lambda^{l_0-1}(\log\lambda)^{k_0}$ is zero, $l_0\mathfrak{q}_{l_0,k_0}=0$.  Together with $l_0>0$ this implies $\mathfrak{q}_{l_0,k_0}= 0$, which is a contradiction. So we must have that
\begin{equation}\label{claimfinalized}
	\mathcal{B}_{\lambda}(x)=0\implies \frac{\delta}{\delta\Phi(x)}\bigl(I_{WZ}+I_{t\overline{t}}[\lambda]\bigr)=-d\lambda\,\sqrt{\tilde{g}}\left(\tilde{t}_{\m\n}\tilde{t}^{\m\n}-\frac{1}{d-1}(\tilde{t}_\m^\m)^2\right)e^{-d\Phi},
\end{equation}
which was the desired claim.
\subsection{$d\geq 5$}
In higher dimensions the deformation contains higher counterterms. In this case the flow is
\begin{equation}\label{flowhigherd}
	\frac{\partial}{\partial\lambda}\left(I_{t\overline{t}}+\sum^\infty_{n= 2,n\neq \f{d}{2}}I_{ct}^{(n)}\right)=\int d^dx\sqrt{g}X.
\end{equation}
Here $\tilde{t}_{\m\n}$ is the stress tensor of the action (the $X$ operator is given by \eqref{xoperator2}):
\begin{equation}\label{curlyigend}
\begin{aligned}
\mathcal{I}_{\lambda}&=I_m[\tilde{g}]+I_{WZ}[\Phi,\tilde{g}]+\int d^dx\sqrt{g}\int_0^{\lambda} d\bar{\lambda}\,X-\sum^\infty_{n= 1,n\neq \f{d}{2}}I_{ct}^{(n)}\\&=I_m[\tilde{g}]+I_{WZ}[\Phi,\tilde{g}]+I_{t\overline{t}}[\lambda]-\frac{\alpha_d}{2\lambda^{\frac{d-2}{d}}}\int d^dx \sqrt{g}R.
\end{aligned}
\end{equation}
Using this stress tensor and the flow \eqref{flowhigherd} we can see that
\begin{equation}\label{ttflowgend}
\frac{\partial}{\partial\lambda}I_{t\overline{t}}=\int d^dx\sqrt{\tilde{g}}\left(\tilde{t}_{\m\n}\tilde{t}^{\m\n}-\frac{1}{d-1}(\tilde{t}_\m^\m)^2\right)e^{-d\Phi}.
\end{equation}
The action \eqref{curlyigend} and the flow equation above can be used to follow analogous steps leading to \eqref{curlybode} to write
\begin{equation}\label{curlybodegend}
	\frac{\partial \mathcal{B}_{\lambda}(x)}{\partial\lambda}=-4\int d^dy e^{-d\Phi}\left(\tilde{t}^{\m\n}-\frac{1}{d-1}\tilde{g}^{\m\n}\tilde{t}^\rho_\rho\right)(y)\frac{\delta\mathcal{B}_{\lambda}(x)}{\delta \tilde{g}^{\m\n}(y)}.
\end{equation}
Now we extract the divergences of $I_{t\overline{t}}$ and define
\begin{equation}
	I^{\text{finite}}_{t\overline{t}}[\lambda]\equiv I_{t\overline{t}}[\l]+\sum^\infty_{n= 2,n\neq \f{d}{2}} I_{ct}^{(n)}+\frac{1}{d}\log \frac{\lambda}{\epsilon}\int d^dx\sqrt{g}\mathcal{A},
\end{equation}
where $\epsilon$ is a cutoff that will not be relevant in the final result. The action $I^{\text{finite}}_{t\overline{t}}$ goes to zero at $\lambda\rightarrow 0$; this follows from the behavior of $X$ operator in this limit (see footnote \ref{footnotexfinite}). Using this we can write 
\begin{equation}\label{curlybhigherd}
	\begin{aligned}
		\mathcal{B}_{\lambda}(x)&=\frac{\delta}{\delta\Phi(x)}\left(I_{WZ}+I^{\text{finite}}_{t\overline{t}}[\lambda]-\sum^\infty_{n= 2,n\neq \f{d}{2}} I_{ct}^{(n)}-\frac{1}{d}\log \frac{\lambda}{\epsilon}\int d^dx\sqrt{g}\mathcal{A}\right)\\
        &+d\lambda\sqrt{\tilde{g}}\left(\tilde{t}_{\m\n}\tilde{t}^{\m\n}-\frac{1}{d-1}(\tilde{t}_\m^\m)^2\right)e^{-d\Phi}\\
		&=\sqrt{g}\mathcal{A}+\frac{\delta I^{\text{finite}}_{t\overline{t}}}{\delta\Phi(x)}+\frac{\alpha_d}{\lambda^{\frac{d-2}{d}}}\sum^\infty_{n= 2,n\neq \f{d}{2}}\sqrt{g}\,C_\m^{(n)\m}+d\lambda\sqrt{\tilde{g}}\left(\tilde{t}_{\m\n}\tilde{t}^{\m\n}-\frac{1}{d-1}(\tilde{t}_\m^\m)^2\right)e^{-d\Phi}\\
		&=\frac{\delta I^{\text{finite}}_{t\overline{t}}}{\delta\Phi(x)}+d\lambda\sqrt{g}\left(X+\frac{\mathcal{A}}{d\lambda}\right).
	\end{aligned}
\end{equation}
where in the second line we used the fact that $I_{ct}^{(n)}$ only depends on $\Phi$ through $g_{\m\n}=e^{2\Phi}\tilde{g}_{\m\n}$ and the fact that the integrated anomaly is Weyl invariant. Note that \eqref{curlybhigherd} goes to zero as $\lambda\rightarrow 0$ due to the fact that the most singular term in $X$ is $-\frac{\mathcal{A}}{d\lambda}$. Note that in odd dimensions, we have no anomaly or Wess-Zumino action in \eqref{curlybhigherd}. Since the $\lambda\rightarrow 0$ limit of $d\lambda X$ is vanishing in odd dimensions, \eqref{curlybhigherd} still implies that $\mathcal{B}_\lambda$ vanishes as $\lambda\rightarrow 0$. 

Now since $\mathcal{B}_{\lambda}$ satisfies the differential equation \eqref{curlybodegend} and $\lim_{\lambda\rightarrow0}\mathcal{B}_{\lambda}\rightarrow0$ for $d\geq 5$ we can repeat exactly the argument leading to \eqref{claimfinalized} to show that 
\begin{equation}
\frac{\delta}{\delta\Phi(x)}\bigl(I_{WZ}+I_{t\overline{t}}[\lambda]\bigr)=-d\lambda\,\sqrt{\tilde{g}}\left(\tilde{t}_{\m\n}\tilde{t}^{\m\n}-\frac{1}{d-1}(\tilde{t}_\m^\m)^2\right)e^{-d\Phi}.
\end{equation}
Consequently, the Wess-Zumino action $I_{WZ}$ and the deformation $I_{t\overline{t}}$ together contribute to give the last term in the equation of motion \eqref{eomfirstappendix}.

\section{Conformal geometry and anomaly effective actions}\label{cfts}
Here we collect some mathematical results in conformal geometry relevant for anomaly effective actions. In 2d the anomaly effective action in nonlocal form is written as 
\be
I = \f{c}{96\pi} \int d^2 x \sqrt{g} R \Box^{-1} R,
\ee
and is known as the Polyakov action. The anomaly effective action is often written in local form as 
\be\label{wz0}
I = \f{c}{24\pi} \int d^2 x \sqrt{g} \left((\nabla\Phi)^2 -\Phi R \right).
\ee
We will see that we can write analogous anomaly effective actions in higher dimensions using some objects from conformal geometry.

Let's first discuss the GJMS operators $P_{2k}$ \cite{https://doi.org/10.1112/jlms/s2-46.3.557}, which are a family of conformally covariant differential operators. They scale as 
\be\label{transflaw00}
P_{2k}(e^{2\Phi}\tilde g) = e^{(-d/2-k)\Phi}P_{2k}(\tilde g) e^{(d/2-k)\Phi}.
\ee
On flat space these are just given by $P_{2k} = (-\Box)^k = (-\nabla^2)^k$. We also have the Branson $Q_{2k}$ curvatures \cite{BransonOrsted1991, Branson1995}, which are scalars built of curvatures and derivatives of curvatures. They can be defined as $P_{2k} 1 = \f{d-2k}{2} Q_{2k}$. Using this, we see that the $Q_{2k}$ transforms as 
\be\label{transflaw0}
e^{\left(d/2 +k\right)\Phi}Q_{2k}(e^{2\Phi}\tilde g) = \f{1}{d/2 - k}P_{2k}(\tilde g) e^{\left(d/2 - k\right)\Phi}\,.
\ee
As seen from the transformation laws above, the $P_{2k}$ operators and the $Q_{2k}$ curvatures also depend on spacetime dimensionality $d$, but this dependence is left implicit. We can write explicit formulas for these operators and curvatures in some simple cases. For $k=1$ we have the conformal Laplacian and the Ricci scalar:
\be
P_2 = -\Box + \f{d-2}{4(d-1)} R = - \Box + \f{d-2}{2} Q_2\,,\qquad Q_2 = \f{R}{2(d-1)}\,.
\ee
For $k=2$ we have (see e.g. \cite{hangyang})
\be
P_4 = \Box^2 + \nabla_\mu\!\left[\left(
\frac{4}{d-2}\,R^{\mu\nu} -\frac{d^2-4d+8}{2(d-1)(d-2)}\,R\,g^{\mu\nu}\right)\nabla_\nu 
\right]+\frac{d-4}{2}\,Q_4 ,
\ee
with
\be
Q_4 = -\frac{1}{2(d-1)}\Box R
-\frac{2}{(d-2)^2} R_{\mu\nu}R^{\mu\nu}
+\frac{d^3-4d^2+16d-16}{8(d-1)^2(d-2)^2} R^2 .
\ee
$P_4$ is called the Paneitz operator \cite{Paneitz2008, Fradkin:1981jc}, and is just a special case of the GJMS family. As the reader can probably guess, these expressions get convoluted quickly.   

In the critical case $2k=d$, which is the case we will need, the transformation laws \eqref{transflaw00}-\eqref{transflaw0} become
\be\label{transflaw}
P_{d} = e^{-d\Phi} \tilde P_{d}\,,\qquad e^{d\Phi}Q_d = \tilde Q_d +\tilde P_d \Phi\,.
\ee
where we defined $P_d \defeq P_d(g)$, $Q_d \defeq Q_d(g)$, $\tilde{Q}_d \defeq Q_d(\tilde{g})$, and $\tilde{P}_d \defeq P_d(\tilde{g})$, with $g_{\m\n} = e^{2\Phi} \tilde{g}_{\m\n}$. The affine transformation law for $Q_d$ requires carefully taking the limit $2k \rightarrow d$ in \eqref{transflaw0}. From now on we will restrict to the critical case $2k=d$.

The $Q$ curvature can be decomposed in terms of the sum of the Euler density, a total derivative term, and Weyl invariants \cite{Graham2004Ambient, Alexakis:2005fu}. The $Q$ curvature is connected to the A-type anomaly in the following sense. Physicists usually write the trace anomaly in a basis where the A-type anomaly is given by the Euler density, while the B-type anomaly is given by Weyl invariant terms: $(4\pi)^{d/2}T^\m_\m = a_d E_d - c_i I_i$ for Weyl invariants $I_i$ and suitable dimension-dependent coefficients $a_d$ and $c_i$. We will use a normalization for the Euler density $E_d$ in which $(4\pi)^{d/2}(d/2)!\chi(\mathcal{M}) =\int \sqrt{g}\, E_d$, and our stress tensor convention is $T_{\m\n} = -\f{2}{\sqrt{g}} \f{\d W}{\d g^{\m\n}}$. We can write this in a different basis, where the A-type anomaly is given by the $Q$ curvature. This modifies the coefficients of the Weyl invariants.  For example, in $d=4$, we have 
\be
(4\pi)^2T^\m_\m = a_4 E_4 -c W^2\simeq 4a_4 Q_4 -(c-a_4)W^2\,,
\ee
while for $d=6$ we have
\be
(4\pi)^3T^\m_\m = a_6 E_6 -c_1 I_1 - c_2 I_2 - c_3 I_3 \simeq 6 a_6Q_6 -(c_1-12a_6)I_1 - (c_2-3a_6)I_2 - (c_3+a_6)I_3\,,
\ee
where the $\simeq$ means up to total derivatives, and the $I_i$ represent Weyl invariants that are not worth writing out explicitly (see e.g. \cite{Bugini:2016nvn} for explicit expressions). 

In AdS/CFT we have $(4\pi)^{d/2}T^\m_\m = d a_d Q_d$ up to total derivatives for even $d$ \cite{GrahamZworski2003, feff}. To see how to produce this from an effective action, first consider the nonlocal Riegert action \cite{Riegert:1984kt} (we will use $S$ instead of $I$ below to denote the actions without the normalization used in the physics literature),
\be\label{nonlocalform}
S_R[g] = \frac{1}{2} \int d^d x \sqrt{g} \,Q_d P_d^{-1} Q_d\,.
\ee
The local form of the action is written as 
\be\label{localform}
S_R[g]-S_R[\tilde{g}] = S_{WZ}[\Phi,\tilde g] = \int d^d x \sqrt{\tilde g} \left(\Phi \tilde{Q}_d + \f 1 2 \Phi \tilde{P}_d \Phi\right).
\ee
Using \eqref{transflaw} we have 
\be\label{transflaw2}
\sqrt{g} Q_d( g) = \sqrt{\tilde{g}} e^{d\Phi} Q_d(e^{2\Phi} \tilde{g}) = \sqrt{\tilde g}(\tilde{Q}_d + \tilde P_d \Phi) \implies \f{\d}{\d\Phi} \int d^d x \sqrt{g} Q_d f  = \sqrt{\tilde g} \tilde P_d f= \sqrt{g} P_d f\,.
\ee
In the second-to-last equality we used self-adjointness of $\tilde{P}_d$. Defining densities $\widehat{Q}_d \defeq \sqrt{g} Q_d$ and $\widehat{P}_d \defeq \sqrt{g} P_d$ lets us write the Riegert action as 
\be
S_R = \frac{1}{2}\int d^d x \,\widehat{Q}_d \widehat{P}_d^{-1} \widehat{Q}_d\,.
\ee
Now we use $\d\widehat{Q}_d(x)/\d\Phi(y) =
\widehat{P}_d \d^{(d)}(x-y) $ and $\d\widehat{P}_d^{-1}(x)/\d\Phi(y) = 0$ to get 
\be
\f{\d S_R}{\d\Phi(y)} = \int d^d x \left(\f{\d}{\d\Phi(y)}\widehat{Q}_d(x)\right) \widehat{P}_d^{-1} \widehat{Q}_d =  \sqrt{g}\,  Q_d\,.
\ee
In both equalities we used self-adjointness of $P_d$. 

We can also vary the local form \eqref{localform}:
\be\label{localvariation}
\f{\d S_{WZ}}{\d \Phi} = \sqrt{\tilde{g}} (\tilde{Q}_d + \tilde{P}_d \Phi) = \sqrt{g}  Q_d
\ee
where in the second equality we used \eqref{transflaw2}. Thus the anomaly effective action can be written as $W = d a_d /(4\pi)^{d/2} S_R = d a_d /(4\pi)^{d/2} S_{WZ}$. Converting the conventions of \cite{Myers:2010tj} to the conventions of this appendix, the coefficient for the A-type anomaly for a holographic CFT is given by 
\begin{equation}\label{anomalycoeff}
    a_{d}=(-1)^\f{d}{2}\frac{d\pi^{\frac{d}{2}}}{8\pi G (\f{d}{2}!)^2}.
\end{equation}
This means that by reintroducing the physics normalization we can write the Wess-Zumino action \eqref{localform} for the holographic CFT as 
\begin{equation}\label{wzlocalholographic}
    I_{WZ}[\Phi,\tilde{g}]=\frac{(-1)^{\frac{d}{2}}}{2^{d+1}\pi G\left(\Gamma\left[\frac{d}{2}\right]\right)^2}\int d^dx\sqrt{\tilde{g}}\left(\Phi \tilde{Q}_d+\frac{1}{2}\Phi\tilde{P}_d\Phi\right).
\end{equation}
With $I_{WZ}=\f{d\,a_d}{(4\pi)^{d/2}}S_{WZ}$, consider the stress tensor $\tilde T^{WZ}_{\m\n}=-\f{2}{\sqrt{\tilde g}}\f{\d I_{WZ}}{\d\tilde g^{\m\n}}$. Under $\tilde g_{\m\n}\to e^{2\sigma}\tilde g_{\m\n}$, the transformation law \eqref{transflaw} gives $\sqrt{\tilde g}\,\tilde P_d\to\sqrt{\tilde g}\,\tilde P_d$ and $\sqrt{\tilde g}\,\tilde Q_d\to\sqrt{\tilde g}\,(\tilde Q_d+\tilde P_d\sigma)$. With the self-adjointness of $\tilde P_d$, this leads to $\d I_{WZ}=\f{d\,a_d}{(4\pi)^{d/2}}\int d^dx\sqrt{\tilde g}\,\sigma\tilde P_d\Phi$. So
\be
\tilde g^{\m\n}\tilde T^{WZ}_{\m\n}=\f{d\,a_d}{(4\pi)^{d/2}}\,\tilde P_d\Phi=\f{d\,a_d}{(4\pi)^{d/2}}\left(e^{d\Phi}Q_d-\tilde Q_d\right).
\ee
Note that the first term involving $e^{d\Phi}Q_d$ in the right-hand side vanishes dues to the equation of motion of the Wess-Zumino action, $\frac{\delta I_{WZ}}{\delta\Phi}=0$. So we have 
\be
\tilde{T}_\m^{WZ,\m}=-\f{d\,a_d}{(4\pi)^{d/2}}\tilde Q_d,
\ee
which implies that the Wess-Zumino trace anomaly has the opposite sign of the trace anomaly of matter theory. Another way to see that this had to happen is to recall that a Weyl transformation corresponds to taking $\tilde{g}_{\m\n}\rightarrow e^{2\sigma}\tilde{g}_{\m\n}$ and $\Phi\rightarrow \Phi-\sigma$. The latter transformation lands us on the anomaly of the matter theory, so the former better give us the negative of this anomaly, to end with a non-anomalous gauge transformation. 

Let's check these formulas for $d=2$, where most readers will find comfort. In this case, $a_2 = -c/6$, so our Riegert action \eqref{nonlocalform} with  coefficient $da_d/(4\pi)^{d/2}$ gives
\be
I_R^{2d} = \f{c}{96\pi} \int d^2 x \sqrt{g} R \Box^{-1}R\,.
\ee
This is the usual nonlocal Polyakov action. In local form we use \eqref{wzlocalholographic} to get 
\be
I_{WZ}^{2d} = -\f{c}{24\pi} \int d^2 x \sqrt{\tilde g} \left( (\tilde \nabla \Phi)^2+\Phi \tilde R \right).
\ee
This is the familiar 2d Wess-Zumino action. In contrast with \eqref{wz0}, we have written the action in terms of the fiducial metric.

\section{Details of sphere partition function $Z[S^d]$}\label{sphererelations}
In this appendix we present some of the details involved in deriving a number of the expressions that are used in Section \ref{sphereZ} when calculating the sphere partition function in the boundary theory. We discuss how the lower limits of the integral \eqref{ittintegrated} behave in both odd and even dimensions. Furthermore we derive the anomaly and the matter actions for the holographic CFT on the sphere.
\addtocontents{toc}{\protect\setcounter{tocdepth}{2}}
\subsection{Odd $d$}
\label{odddlab}
\subsubsection{Analysis of the lower limit of the $I_{t\overline{t}}$ integral}\label{ittoddanalysis}
We start by analyzing the lower limit of the integral
\eqref{ittintegrated} for odd dimensions. This translates to
analyzing \eqref{curlyf},
\begin{equation}\label{ittintegratedapp}
\begin{aligned}
\mathcal{F}(\lambda)
={}&\frac{\vol[S^d]}{4\lambda e^{-d\Phi}}\Bigg[
2-\frac{2}{d}
+2\alpha_d\lambda^{\frac{2}{d}}e^{-2\Phi}\tilde{R}
-2\sqrt{1+
\frac{2(d-2)\alpha_d\lambda^{\frac{2}{d}}
e^{-2\Phi}\tilde{R}}{d-1}}
\\
&+\frac{i^{d-1}\sqrt{\pi}\Gamma[\frac{d+1}{2}]}
{\Gamma[1+\frac{d}{2}]}
\left(
\frac{2(d-2)\alpha_d\lambda^{\frac{2}{d}}
e^{-2\Phi}\tilde{R}}{d-1}
\right)^{\frac{d}{2}}
\\
&+\frac{\sqrt{2}}{d+1}
\sqrt{\frac{d-1}
{(d-2)\alpha_d\lambda^{\frac{2}{d}}e^{-2\Phi}\tilde{R}}}
\,{}_2F_1\left(
\frac{1}{2},\frac{d+1}{2};\frac{d+3}{2};
-\frac{d-1}
{2(d-2)\alpha_d\lambda^{\frac{2}{d}}e^{-2\Phi}\tilde{R}}
\right)
\Bigg],
\end{aligned}
\end{equation}
around $\lambda\rightarrow0$ in odd $d$. We can set
\begin{equation}\label{variablechange}
d=2k+1,\quad
x=\frac{2k-1}{k}\alpha_d
\lambda^{\frac{2}{2k+1}}e^{-2\Phi}\tilde{R},
\qquad k=1,2,\ldots,
\end{equation}
to write \eqref{ittintegratedapp} as
\begin{equation}\label{ittx}
\begin{aligned}
\mathcal{F}(x)
={}&\frac{\vol[S^d]}{4\lambda e^{-(2k+1)\Phi}}\Bigg[
\frac{4k}{2k+1}+\frac{2kx}{2k-1}-2\sqrt{1+x}
\\
&+\frac{(-1)^k\sqrt{\pi}\Gamma[k+1]}
{\Gamma[k+\frac{3}{2}]}x^{k+\frac{1}{2}}
+\frac{1}{(k+1)\sqrt{x}}
\,{}_2F_1\left(
\frac{1}{2},k+1;k+2;-\frac{1}{x}
\right)
\Bigg].
\end{aligned}
\end{equation}
Using the transformation rule for the
hypergeometric functions
\begin{equation}\label{hypercontinue}
\begin{aligned}
{}_2F_1(a,b;c;z)
={}&\frac{\Gamma[c]\Gamma[b-a]}
{\Gamma[b]\Gamma[c-a]}
(-z)^{-a}
\,{}_2F_1\left(a,1-c+a;1-b+a;\frac{1}{z}\right)
\\
&+\frac{\Gamma[c]\Gamma[a-b]}
{\Gamma[a]\Gamma[c-b]}
(-z)^{-b}
\,{}_2F_1\left(b,1-c+b;1-a+b;\frac{1}{z}\right),
\end{aligned}
\end{equation}
with
\begin{equation}
a=\frac{1}{2},\quad b=k+1,\quad c=k+2,\quad
z=-\frac{1}{x},
\end{equation}
we get
\begin{equation}
\begin{aligned}
{}_2F_1\left(\frac{1}{2},k+1;k+2;-\frac{1}{x}\right)
=&\frac{\Gamma[k+2]\Gamma[-k-\frac{1}{2}]}
{\sqrt{\pi}}x^{k+1}
\\
&+\frac{2(k+1)}{2k+1}\sqrt{x}
\,{}_2F_1\left(
\frac{1}{2},-k-\frac{1}{2};\frac{1}{2}-k;-x
\right).
\end{aligned}
\end{equation}
Plugging this into \eqref{ittx}
leads to
\begin{equation}\label{ittxsimplifiedodd}
\begin{aligned}
\mathcal{F}(x)
={}&\frac{\vol[S^d]}{4\lambda e^{-(2k+1)\Phi}}\Bigg[
\frac{4k}{2k+1}+\frac{2kx}{2k-1}-2\sqrt{1+x}
\\
&+\frac{2}{2k+1}
\,{}_2F_1\left(
\frac{1}{2},-k-\frac{1}{2};\frac{1}{2}-k;-x
\right)
\Bigg].
\end{aligned}
\end{equation}
Furthermore, expanding the hypergeometric term around
$x=0$ gives
\begin{equation}
\begin{aligned}
\frac{2}{2k+1}
\,{}_2F_1&\left(
\frac{1}{2},-k-\frac{1}{2};\frac{1}{2}-k;-x
\right)
\\
&={}\frac{2}{2k+1}-\frac{x}{2k-1}
+\frac{3x^2}{4(2k-3)}
-\frac{5x^3}{8(2k-5)}+\mathcal{O}(x^4).
\end{aligned}
\end{equation}
Using this, together with the expansion of $\sqrt{1+x}$,
we can expand \eqref{ittxsimplifiedodd} as
\begin{equation}
\mathcal{F}(x)
=-\frac{k\vol[S^d]}{6\lambda e^{-(2k+1)\Phi}}
\Bigg(
-\frac{3x^2}{4(2k-3)}
+\frac{3x^3}{8(2k-5)}
+\mathcal{O}(x^4)
\Bigg),
\end{equation}
or, written in terms of the original parameters, we have
around $\lambda\rightarrow0$
\begin{equation}\label{ittxsimplified2}
\begin{aligned}
\mathcal{F}&(\lambda)
=\\
&-\frac{(d-1)\vol[S^d]}{6 e^{-d\Phi}}\sum_{n=2}^\infty(-1)^{n+1}\frac{3}{4^nn}\binom{2n-2}{n-1}\frac{1}{\frac{d}{2}-n}\left(\frac{2(d-2)}{d-1}\alpha_d e^{-2\Phi}\tilde{R}\right)^n\lambda^{-1+\frac{2n}{d}}.
\end{aligned}
\end{equation}

\subsubsection{Matter action}
In this subsection we find the matter action for the holographic CFT on a sphere. We will do this by performing a bulk calculation of the asymptotic AdS on-shell action. The matter action \eqref{dbcact} for the solution 
\be
ds^2=\frac{dr^2}{1+r^2}+r^2d\Omega^2_d,
\ee
assuming some cutoff radius $r_c$, is given by
\begin{equation}\label{imodd}
	I_m=\frac{d\vol[S^d]}{8\pi G}\int_0^{r_c} dr\frac{r^d}{\sqrt{1+r^2}}-\frac{d\vol[S^d]}{8\pi G}r_c^{d-1}\sqrt{1+r_c^2}+\sum_{n=0}^{\infty}I_{ct}^{(n)}.
\end{equation}
The bulk and Gibbons-Hawking-York terms in the action together can be written as \cite{Caputa:2019pam}
\begin{equation}
\begin{aligned}\label{bulkghyodd}
    \frac{d\vol[S^d]}{8\pi G}\int_0^{r_c} &dr\frac{r^d}{\sqrt{1+r^2}}-\frac{d\vol[S^d]}{8\pi G}r_c^{d-1}\sqrt{1+r_c^2}\\
    &=-\frac{d\vol[S^d]r_c^{d-1}}{8\pi G}{}_2F_1\left(-\frac{1}{2},\frac{d-1}{2};\frac{d+1}{2};-r_c^2\right).
\end{aligned}
\end{equation}
In odd dimensions, the counterterms on the sphere can be resumed to a closed form
\begin{equation}\label{resummedctodd}
\sum_{n=0}^{\infty}I_{ct}^{(n)}=\frac{(d-1)\vol[S^d]r_c^d}{8\pi G}{}_2F_1\left(-\frac{1}{2},-\frac{d}{2};1-\frac{d}{2};-\frac{1}{r_c^2}\right).
\end{equation}
Plugging \eqref{bulkghyodd} and \eqref{resummedctodd} into \eqref{imodd} and using the inversion formula 
\begin{equation}
    \begin{aligned}
{}_2F_1(a,b;c;z)=&\frac{\Gamma[c]\Gamma[b-a]}{\Gamma[b]\Gamma[c-a]}(-z)^{-a}{}_2F_1(a,1-c+a;1-b+a;z^{-1})\\&+\frac{\Gamma[c]\Gamma[a-b]}{\Gamma[a]\Gamma[c-b]}(-z)^{-b}{}_2F_1(b,1-c+b;1-a+b;z^{-1}),
\end{aligned}
\end{equation}
for 
\begin{equation}
    a=-\frac{1}{2},\quad b=\f{d-1}{2},\quad c=\frac{d+1}{2},\quad z=-r_c^2,
\end{equation}
implies 
\begin{equation}\label{imderivedodd}
    I_m=\frac{d\Gamma\left[-\frac{d}{2}\right]\Gamma\left[\frac{d+1}{2}\right]}{16\pi^{\frac{3}{2}}G}\vol[S^d].
\end{equation}
This is the matter action we will use in the calculation of the sphere partition function at odd dimensions.
\subsection{Even $d$}
\label{evendlab}
\subsubsection{Analysis of the lower limit of the $I_{t\overline{t}}$ integral}\label{ittevenanalysis}
Similar to the case of odd dimensions earlier, we now study the
lower limit of \eqref{ittintegrated} in even dimensions.
This involves analyzing \eqref{curlyf} around
$\lambda\rightarrow0$. We set
\begin{equation}
d=2k,\quad
x=\frac{4(k-1)}{2k-1}\alpha_d
\lambda^{\frac{1}{k}}e^{-2\Phi}\tilde{R},
\end{equation}
to write \eqref{curlyf} as
\begin{equation}\label{ittxeven}
\begin{aligned}
\mathcal{F}(x)
={}&\frac{\vol[S^d]}{4\lambda e^{-2k\Phi}}\Bigg[
2-\frac{1}{k}+\frac{(2k-1)x}{2(k-1)}-2\sqrt{1+x}
\\
&+\frac{i^{2k-1}\sqrt{\pi}\Gamma[k+\frac{1}{2}]}
{\Gamma[k+1]}x^k
+\frac{2}{(2k+1)\sqrt{x}}
\,{}_2F_1\left(
\frac{1}{2},k+\frac{1}{2};k+\frac{3}{2};-\frac{1}{x}
\right)
\Bigg].
\end{aligned}
\end{equation}
We use principal branches for powers and
logarithms. In the intermediate continuation formulas, $k$
is kept noninteger; the limit to integer $k$ will be
taken after combining the singular terms. Using \eqref{hypercontinue} with
\begin{equation}
a=\frac{1}{2},\quad
b=k+\frac{1}{2},\quad
c=k+\frac{3}{2},\quad
z=-\frac{1}{x},
\end{equation}
we get
\begin{equation}
\begin{aligned}
{}_2F_1\left(
\frac{1}{2},k+\frac{1}{2};k+\frac{3}{2};-\frac{1}{x}
\right)
={}&\frac{\Gamma[k+\frac{3}{2}]\Gamma[-k]}
{\sqrt{\pi}}x^{k+\frac{1}{2}}
\\
&+\frac{2k+1}{2k}\sqrt{x}
\,{}_2F_1\left(\frac{1}{2},-k;1-k;-x\right).
\end{aligned}
\end{equation}
So, using the Euler reflection formula $\Gamma[z]\Gamma[1-z]=\f{\pi}{\sin(\pi z)}$, the coefficients of $x^k$ in \eqref{ittxeven}
combine as
\begin{equation}
\begin{aligned}
&\frac{i^{2k-1}\sqrt{\pi}\Gamma[k+\frac{1}{2}]}
{\Gamma[k+1]}
+\frac{\Gamma[k+\frac{1}{2}]\Gamma[-k]}{\sqrt{\pi}}
\\
&\qquad=
\frac{\Gamma[k+\frac{1}{2}]\Gamma[-k]}{\sqrt{\pi}}
\left(1-i^{2k-1}\sin(\pi k)\right)
=\frac{i^{2k}\sqrt{\pi}\Gamma[-k]}
{\Gamma[\frac{1}{2}-k]}.
\end{aligned}
\end{equation}
Then \eqref{ittxeven} can be written as
\begin{equation}
\begin{aligned}
\mathcal{F}(x)
={}&\frac{\vol[S^d]}{4\lambda e^{-2k\Phi}}\Bigg[
2-\frac{1}{k}+\frac{(2k-1)x}{2(k-1)}-2\sqrt{1+x}
\\
&+\frac{\sqrt{\pi}\Gamma[-k]}{\Gamma[\frac{1}{2}-k]}
(-x)^k
+\frac{1}{k}
\,{}_2F_1\left(\frac{1}{2},-k;1-k;-x\right)
\Bigg].
\end{aligned}
\end{equation}
Expanding the hypergeometric part around $x=0$, we have
\begin{equation}
\frac{1}{k}
\,{}_2F_1\left(\frac{1}{2},-k;1-k;-x\right)
=\frac{1}{k}-\frac{x}{2(k-1)}
+\sum_{n=2}^{\infty}
\frac{(-1)^n}{4^n}\binom{2n}{n}\frac{x^n}{k-n}.
\end{equation}
Combining this with the expansion of $\sqrt{1+x}$, the
constant and linear terms cancel, so we can write
\begin{equation}\label{ittxevensimplified}
\begin{aligned}
\mathcal{F}(x)
={}&\frac{4^{k-1}\sqrt{\pi}\Gamma[-k]}
{\Gamma[\frac{1}{2}-k]}
\left(-\frac{(k-1)\alpha_d\tilde{R}}{2k-1}\right)^k
\vol[S^d]
\\
&-\frac{(2k-1)\vol[S^d]}{6\lambda e^{-2k\Phi}}
\sum_{n=2}^{\infty}
(-1)^{n+1}\frac{3}{4^n n}
\binom{2n-2}{n-1}\frac{x^n}{k-n}.
\end{aligned}
\end{equation}
For positive integer $k$, the first term has a pole from
$\Gamma[-k]$, while the $n=k$ term in the sum has a
corresponding pole. To evaluate their sum, we take
$k\rightarrow k+\varepsilon$ and combine these terms before
sending $\varepsilon\rightarrow0$. The smooth geometric
factors $\vol[S^d]$, $\alpha_d$, and $\tilde{R}$ are held
fixed during this regularization. Let us first focus on the first term. We have
\begin{equation}\label{firstterm}
\frac{\sqrt{\pi}\Gamma[-k-\varepsilon]}
{\Gamma[\frac{1}{2}-k-\varepsilon]}
=
\sqrt{\pi}\frac{\Gamma[-\varepsilon]}
{\Gamma[\frac{1}{2}-\varepsilon]}
\prod_{m=1}^{k}
\frac{m-\frac{1}{2}+\varepsilon}{m+\varepsilon}.
\end{equation}
Expanding the Gamma function part leads to
\begin{equation}
\sqrt{\pi}\frac{\Gamma[-\varepsilon]}
{\Gamma[\frac{1}{2}-\varepsilon]}
=-\frac{1}{\varepsilon}+2\log2+\mathcal{O}(\varepsilon).
\end{equation}
Furthermore, the product can be expanded as
\begin{equation}
\prod_{m=1}^{k}
\frac{m-\frac{1}{2}+\varepsilon}{m+\varepsilon}
=
\frac{1}{4^k}\binom{2k}{k}
\left(
1+2\varepsilon(H_{2k}-H_k)+\mathcal{O}(\varepsilon^2)
\right),
\end{equation}
where $H_k$ and $H_{2k}$ are harmonic numbers. Thus
\eqref{firstterm} can be written as
\begin{equation}
\frac{\sqrt{\pi}\Gamma[-k-\varepsilon]}
{\Gamma[\frac{1}{2}-k-\varepsilon]}
=
-\frac{\binom{2k}{k}}{4^k}
\left(
\frac{1}{\varepsilon}
+2(H_{2k}-H_k-\log2)+\mathcal{O}(\varepsilon)
\right).
\end{equation}
Also, expanding the prefactors under
$k\rightarrow k+\varepsilon$, the first term in
\eqref{ittxevensimplified} becomes
\begin{equation}\label{gammaterm}
\begin{aligned}
&\frac{4^{k+\varepsilon-1}\sqrt{\pi}\Gamma[-k-\varepsilon]}
{\Gamma[\frac{1}{2}-k-\varepsilon]}
\left(
-\frac{(k+\varepsilon-1)\alpha_d\tilde{R}}
{2k+2\varepsilon-1}
\right)^{k+\varepsilon}\vol[S^d]
\\
&\quad=
-\frac{\vol[S^d]}{4}\binom{2k}{k}
\left(-\frac{(k-1)\alpha_d\tilde{R}}{2k-1}\right)^k
\Bigg(
\frac{1}{\varepsilon}+2(H_{2k}-H_k)
\\
&\qquad\qquad+
\log\left(-\frac{(k-1)\alpha_d\tilde{R}}{2k-1}\right)
+\frac{k}{(2k-1)(k-1)}
+\mathcal{O}(\varepsilon)
\Bigg).
\end{aligned}
\end{equation}
Now let us look at the sum in \eqref{ittxevensimplified}.
The $n=k$ term produces the logarithmic divergence.
To see this, set $k\rightarrow k+\varepsilon$ in the $n^{th}$
term, then set $n=k$ and expand:
\begin{equation}\label{keqn}
	\begin{aligned}
		  -&\frac{(2(k+\varepsilon)-1)\vol[S^d]}{6\lambda e^{-2(k+\varepsilon)\Phi}}(-1)^{k+1}\frac{3}{4^{k}k}\binom{2k-2}{k-1}\frac{1}{\varepsilon}\left(\frac{4(k+\varepsilon-1)}{2k+2\varepsilon-1}\alpha_d \lambda^{\frac{1}{k+\varepsilon}}e^{-2\Phi}\tilde{R}\right)^k\\
		  =&\frac{\vol[S^d]}{4}\binom{2k}{k}\left(-\frac{(k-1)\alpha_d\tilde{R}}{2k-1}\right)^k\Bigg(\frac{1}{\varepsilon}+\frac{2}{2k-1}+\frac{k}{(2k-1)(k-1)}+2\Phi\\&-\frac{1}{k}\log\lambda+\mathcal{O}(\varepsilon)\Bigg).
	\end{aligned}
\end{equation}
Adding \eqref{gammaterm} and \eqref{keqn} and taking
$\varepsilon\rightarrow0$ gives
\begin{equation}
\begin{aligned}\label{logtermstteven}
    \frac{\vol[S^d]}{2}\binom{2k}{k}\left(-\frac{(k-1)\alpha_d\tilde{R}}{2k-1}\right)^k\Bigg(\frac{1}{2k-1}&+\Phi-\frac{1}{2k}\log\lambda-(H_{2k}-H_k)\\
    &-\frac{1}{2}\log\left(-\frac{(k-1)\alpha_d\tilde{R}}{2k-1}\right)\Bigg).
\end{aligned}
\end{equation}
Using this to replace the divergent terms in \eqref{ittxevensimplified}, we can write it in terms
of the original parameters as $\lambda\rightarrow0$:
\begin{equation}\label{ittexpansioneven}
\begin{aligned}
    &\mathcal{F}(\lambda)=\frac{\vol[S^d]}{2}\binom{d}{\f{d}{2}}\left(-\frac{(d-2)\alpha_d\tilde{R}}{2(d-1)}\right)^{\frac{d}{2}}\Bigg(\frac{1}{d-1}+\Phi-\frac{1}{d}\log\lambda-(H_{d}-H_{\frac{d}{2}})\\
    &-\frac{1}{2}\log\left(-\frac{(d-2)\alpha_d\tilde{R}}{2(d-1)}\right)\Bigg)\\
    &-\frac{(d-1)\vol[S^d]}{6 e^{-d\Phi}}\sum_{n=2,n\neq \frac{d}{2}}^\infty(-1)^{n+1}\frac{3}{4^nn}\binom{2n-2}{n-1}\frac{\lambda^{-1+\frac{2n}{d}}}{\frac{d}{2}-n}\left(\frac{2(d-2)}{d-1}\alpha_d e^{-2\Phi}\tilde{R}\right)^n.
\end{aligned}
\end{equation}

\subsubsection{Anomaly action}
\label{wzanomeven}
In this subsection we want to derive the anomaly action $I_{WZ}$ for a holographic CFT on a $d$-dimensional sphere. We set $d=2k$. B-type anomalies vanish for conformally flat backgrounds so we only need to discuss the A-type anomaly. As explained in appendix \ref{cfts}, the coefficient for the A-type anomaly for a holographic CFT is given by \eqref{anomalycoeff} 
\begin{equation}
    a_{2k}=(-1)^k\frac{2k\pi^{k}}{8\pi G (k!)^2}.
\end{equation}
Then the trace of the stress tensor is given by
\begin{equation}\label{trace2n}
    \langle T_\mu^\mu\rangle=\f{a_{2k}}{(4\pi)^{k}}E_{2k},
\end{equation}
with the Euler density being normalized by
\begin{equation}
    E_{2k}=\f{(2k)!}{2^k}\delta_{\rho_1}^{[\mu_1}\delta^{\nu_1}_{\sigma_1}\dots \delta^{\mu_k}_{\rho_k}\delta^{\nu_k]}_{\sigma_k}R^{\rho_1\sigma_1}_{\:\:\:\:\:\:\:\: \mu_1\nu_1}R^{\rho_k\sigma_k}_{\:\:\:\:\:\:\:\: \mu_k\nu_k}.
\end{equation}
For a unit round sphere we have 
\begin{equation}
R_{\mu\nu\rho\sigma}=g_{\mu\rho}g_{\nu\sigma}-g_{\mu\sigma}g_{\nu\rho}\implies E_{2k}=(2k)!.
\end{equation}
Thus we can write the anomaly action using \eqref{anomalycoeff} and \eqref{trace2n} for constant $\Phi$ on the unit sphere:
\begin{equation}\label{wzsphereapp}
    I_{WZ}=\int \sqrt{g}\Phi\langle T_\mu^\mu\rangle=\frac{(-1)^{\frac{d}{2}}\pi^{\frac{d}{2}} }{2\pi G\Gamma\left[\frac{d}{2}\right]}\Phi.
\end{equation}
\subsubsection{Matter action}
\label{matseceven}
In this subsection we analyze the matter action $I_m$ for even-dimensional sphere and extract its finite and logarithmically divergent part. Similar to the odd dimensional case we do this via a bulk asymptotic AdS calculation. The matter action \eqref{dbcact} for the solution 
\be
ds^2=\frac{dr^2}{1+r^2}+r^2d\Omega^2_d,
\ee
is given by 
\begin{equation}\label{imeven}
	I_m=\frac{d\vol[S^d]}{8\pi G}\int_0^{r_c} dr\frac{r^d}{\sqrt{1+r^2}}-\frac{d\vol[S^d]}{8\pi G}r_c^{d-1}\sqrt{1+r_c^2}+\sum_{n=0,n\neq \frac{d}{2}}^{\infty}I_{ct}^{(n)}.
\end{equation}
For the bulk term integrand we expand at large $r$
\begin{equation}\label{bulklarger}
	\frac{r^d}{\sqrt{1+r^2}}=\sum_{k=0}^\infty \binom{-\frac{1}{2}}{k}r^{d-1-2k}=\sum_{k<\frac{d}{2}} \binom{-\frac{1}{2}}{k}r^{d-1-2k}+ \binom{-\frac{1}{2}}{\frac{d}{2}}r^{-1}+\sum_{k>\frac{d}{2}}\binom{-\frac{1}{2}}{k}r^{d-1-2k},
\end{equation}
where the combinations with $-\frac{1}{2}$ are to be interpreted with gamma functions. The sum with $k<\frac{d}{2}$ leads to power law divergences after integration which are cancelled by the counterterms. The sum with $k>\frac{d}{2}$ leads to terms that vanish at large $r$. Note that this expansion is only valid when we are studying the integral near its upper limit which is the point that is of interest to us. Using the fact that $\binom{-\frac{1}{2}}{\frac{d}{2}}=(-1)^{\frac{d}{2}}\frac{1}{4^\frac{d}{2}}\binom{d}{\frac{d}{2}}$, we have using \eqref{bulklarger}
\begin{equation}\label{intexpansion}
\begin{aligned}
    \int_0^{r_c} dr\frac{r^d}{\sqrt{1+r^2}}=&(\text{positive powers of $r_c$})+(-1)^{\frac{d}{2}}\frac{1}{4^\frac{d}{2}}\binom{d}{\frac{d}{2}}\log r_c\\
    &+(-1)^{\frac{d}{2}}\frac{1}{4^\frac{d}{2}}\binom{d}{\frac{d}{2}}(\log2-C_d)+\mathcal{O}(r_c^{-1}).
\end{aligned}
\end{equation}
$C_d$ is a potential constant part that will be determined soon. The prefactor behind $C_d$ and $\log 2$ are extracted for convenience. To find the constant we can write the following recursion
\begin{equation}\label{recursion}
	\int_0^{r_c} dr\frac{r^d}{\sqrt{1+r^2}}=\frac{r_c^{d-1}}{d}\sqrt{1+r_c^2}-\frac{(d-1)}{d}	\int_0^{r_c} dr\frac{r^{d-2}}{\sqrt{1+r^2}}.
\end{equation}
We can extract a constant from the first term by
\begin{equation}\label{constantfirstterm}
	\frac{r_c^{d-1}}{d}\sqrt{1+r_c^2}=\frac{1}{d}\sum_{k=0}^{\infty}\binom{\frac{1}{2}}{k}r_c^{d-2k}=\frac{1}{d}\binom{\frac{1}{2}}{\frac{d}{2}}+\frac{1}{d}\sum_{k=0, k\neq \frac{d}{2}}^{\infty}\binom{\frac{1}{2}}{k}r_c^{d-2k}.
\end{equation}
Using \eqref{intexpansion} together with \eqref{recursion} and \eqref{constantfirstterm} leads to
\begin{equation}\label{cdrecursion}
	C_{d}=C_{d-2}+\frac{1}{d(d-1)}.
\end{equation}
Furthermore, 
\begin{equation}
\int_0^{r_c} dr\frac{1}{\sqrt{1+r^2}}=\log 2+\log r_c+\mathcal{O}(r_c^{-2})\implies C_0=0.
\end{equation}
Thus \eqref{cdrecursion} leads to 
\begin{equation}\label{cd}
	C_d=\sum_{j=1}^{\frac{d}{2}}\frac{1}{2j(2j-1)}=H_{d}-H_{\frac{d}{2}}.
\end{equation}
Consequently, \eqref{cd} plugged into \eqref{intexpansion} leads to 
\begin{equation}
\begin{aligned}
    \frac{d\vol[S^d]}{8\pi G}\int_0^{r_c} dr\frac{r^d}{\sqrt{1+r^2}}=&(\text{positive powers of $r_c$})\\
    &+\frac{(-1)^{\frac{d}{2}}d\vol[S^d]}{4^{\frac{d}{2}}8\pi G}\binom{d}{\frac{d}{2}}\left(\log(2r_c)-H_{d}+H_{\frac{d}{2}}\right).
\end{aligned}
\end{equation}
This together with expanding the Gibbons-Hawking-York term in \eqref{imeven} gives 
\begin{equation}\label{imevenfinal}
	\begin{aligned}
	I_m=&\frac{(-1)^{\frac{d}{2}}}{4^{\frac{d}{2}}}\frac{d\vol[S^d]}{8\pi G}\binom{d}{\frac{d}{2}}\left(\frac{1}{d-1}-H_{d}+H_{\frac{d}{2}}+\log 2+\lim_{r_c\rightarrow \infty}\log r_c\right)\\
	=&\frac{\vol[S^d]}{2}\binom{d}{\frac{d}{2}}\left(-\frac{(d-2)\alpha_d\tilde{R}}{2(d-1)}\right)^{\frac{d}{2}}\Bigg(\frac{1}{d-1}-\frac{1}{d}\lim_{\epsilon\rightarrow 0}\log\epsilon-(H_{d}-H_{\frac{d}{2}})\\
	&-\frac{1}{2}\log\left(-\frac{(d-2)\alpha_d\tilde{R}}{2(d-1)}\right)+\frac{i\pi}{2}\Bigg),
	\end{aligned}
\end{equation}
where we used \eqref{params} and the scheme $\epsilon=\frac{4\pi G}{dr_c^d}$ for taking the asymptotic limit. This scheme is chosen so that in the calculation of the sphere partition function in section \ref{sphereZ} we don't have any ambiguous constant to fix.
\addtocontents{toc}{\protect\setcounter{tocdepth}{3}}

\section{Details of thermal partition function $Z[S^1\times S^{d-1}]$}
\label{s1sd1ker}
In this appendix, we shall outline the kernel for computing the energies at finite cutoff for the case of non-toroidal geometries. Consider a CFT on the background
\begin{align}
    ds^2=d\tau^2+r_c^2d\Omega_{d-1}^2.\label{cftback}
\end{align}

The deformed energies are given by equation (5.12) of \cite{Hartman:2018tkw} 
\begin{align}
    E=\frac{(d-1)r_c^{d-1}\vol [S^{d-1}]}{2d\lambda}\left(1+\frac{(d-2)d\lambda^{\frac{2}{d}}\alpha_d}{r_c^2}-\sqrt{1-\frac{4dE_0\lambda}{(d-1)\vol [S^{d-1}]r_c^{d-1}}+\frac{2(d-2)d\lambda^{\frac{2}{d}}\alpha_d}{r_c^2}}\right),
    \label{edef}
\end{align}
where $E_0$ is the undeformed energy. To simplify  the 
notation, we shall use the variables, 
\begin{align}
    \hat{\lambda}&=\frac{\lambda d}{2(d-1)r_c^{d-1}\vol [S^{d-1}]}\nonumber\\
    a&=\frac{(d-2)d\alpha_d}{r_c^2}\left(\frac{ d}{2(d-1)r_c^{d-1}\vol [S^{d-1}]}\right)^{-\frac{2}{d}}.
    \label{redefvar}
\end{align}
In terms of these variables, the expression above for the deformed energies can be written as
\begin{align}
    E=\frac{1}{4\hat{\lambda}}\left(1+{a\hat{\lambda}^{\frac{2}{d}}}-\sqrt{1-8\hat{\lambda}E_0+{2a\hat{\lambda}^{\frac{2}{d}}}}\right).\label{edfensim}
\end{align}
The reader might be worried that the expression for energy above is divergent in the limit $\lambda\rightarrow 0$ for $d>4$. This is a reflection of the fact that for $d>4$, we have neglected the contribution from counterterms of quadratic and higher order in curvature in \eqref{edef}. These higher curvature counterterms would modify the expression \eqref{edef}. But for our purposes of computing the high-temperature partition function to the first subleading order, it suffices to use the expression \eqref{edef}.

A useful observation that helps in obtaining the kernel easily is to note that the above expression is exactly similar to the toroidal case when expressed in terms of the shifted energies $E-\frac{a\hat{\lambda}^{\frac{2}{d}-1}}{4}$, see equation (5.5) of \cite{Hartman:2018tkw}, 
\begin{align}
    E-\frac{a\hat{\lambda}^{\frac{2}{d}-1}}{4}=\frac{1}{4\hat{\lambda}}\left(1-\sqrt{1-8\hat{\lambda}\left(E_0-\frac{a\hat{\lambda}^{\frac{2}{d}-1}}{4}\right)}\right).\label{defedef}
\end{align}
With this observation, we can immediately write the kernel for the deformation of the energies as
\begin{align}
    e^{-\beta E}=\int d\beta' e^{-\beta' E_0}K(\beta,\beta'),\label{kernel}
\end{align}
where
\begin{align}
    K(\beta,\beta')=\frac{\beta}{\beta'^{\frac{3}{2}}\sqrt{-8\pi\hat{\lambda}}    }\exp{{\frac{(\beta'-\beta)^2}{8\hat{\lambda}\beta'}+\frac{(\beta'-\beta)}{4\hat{\lambda}}a\hat{\lambda}^{\frac{2}{d}}}}.
    \label{kernelnontorus}
\end{align}
It then follows that 
\begin{align}
    Z_{\text{def}}(\beta)=\int d\beta' K(\beta,\beta')Z(\beta')\label{zdefkers1sd1}.
\end{align}

\small
\bibliographystyle{jhep}
\bibliography{references.bib}
\end{document}